\documentclass[11pt,letterpaper]{article}
\usepackage[margin=1in]{geometry}
\ifdefined\XeTeXversion\else
  \usepackage[T1]{fontenc}
  \usepackage{lmodern}
\fi
\usepackage{amsmath,amssymb,amsthm}
\usepackage{enumitem}
\usepackage{xcolor,tikz}
\usetikzlibrary{arrows.meta}
\definecolor{inkblue}{RGB}{27,63,112}
\definecolor{inkgreen}{RGB}{12,92,71}
\definecolor{softblue}{RGB}{239,245,251}
\definecolor{softgreen}{RGB}{239,248,239}
\definecolor{navyedge}{RGB}{63,89,140}
\definecolor{graphline}{RGB}{50,60,71}
\usepackage[unicode,colorlinks=true,linkcolor=inkblue,citecolor=inkgreen,urlcolor=inkblue,
  bookmarksnumbered=true,bookmarksopen=true,bookmarksopenlevel=1]{hyperref}
\newcommand{\titlebreak}{\\[4pt]}
\newcommand{\papertitle}{%
  Polynomial-Size Multicut-Mimicking Networks\titlebreak
  and Polynomial Kernels for\titlebreak
  Edge Multiway Cut and Edge Multicut}
\author{Zimo Sheng$^1$, Mingyu Xiao$^2$\\[.5em]
  \normalsize $^1$Anhui University\\
  $^2$University of Electronic Science and Technology of China\\[.5em]
  \small\href{mailto:shengzimo2016@gmail.com}{\texttt{shengzimo2016@gmail.com}}%
  \qquad\href{mailto:myxiao@gmail.com}{\texttt{myxiao@gmail.com}}}
\makeatletter
\let\authorblock\@author
\makeatother
\hypersetup{
  pdftitle={\papertitle},
  pdfsubject={Multicut-mimicking networks, kernels, and parameter transformations},
  pdfauthor={Zimo Sheng, Mingyu Xiao}}
\setlist{leftmargin=*,topsep=4pt,itemsep=2pt,parsep=0pt}
\newtheorem{theorem}{Theorem}[section]
\newtheorem{lemma}[theorem]{Lemma}
\newtheorem{proposition}[theorem]{Proposition}
\newcommand{\propref}[1]{\hyperref[#1]{Proposition~\ref*{#1}}}
\newcommand{\dem}{\mathcal D}
\newcommand{\ind}[1]{\mathbf{1}\!\left[#1\right]}
\newcommand{\problemstatement}[5]{%
  \par\smallskip\begingroup
  \setlength{\fboxsep}{7pt}%
  \noindent\fbox{\begin{minipage}{\dimexpr\linewidth-2\fboxsep-2\fboxrule\relax}
    \setlength{\parindent}{0pt}%
    \textsc{#1}\par\smallskip
    \textbf{Input.} #2\par
    \textbf{Parameter.} #3\par
    \textbf{#4.} #5%
  \end{minipage}}\par
  \endgroup\smallskip}
\newcommand{\Part}{\mathcal P}
\newcommand{\YES}{\textnormal{\textsc{yes}}}
\newcommand{\NO}{\textnormal{\textsc{no}}}
\newcommand{\EMC}{\textnormal{\textsc{Edge Multiway Cut}}}
\newcommand{\VMC}{\textnormal{\textsc{Vertex Multiway Cut}}}
\newcommand{\EMult}{\textnormal{\textsc{Edge Multicut}}}
\newcommand{\Q}{\mathbb{Q}}
\newcommand{\F}{\mathbb{F}}
\newcommand{\E}{\mathbb{E}}
\newcommand{\opt}{\operatorname{opt}}
\newcommand{\rk}{\operatorname{rank}}
\newcommand{\sgn}{\operatorname{sgn}}
\newcommand{\A}{\mathcal{A}}
\newcommand{\W}{\mathcal{W}}
\newcommand{\R}{\mathcal{R}}
\newcommand{\clist}{\mathcal{I}}
\newcommand{\step}[1]{\par\smallskip\noindent\textit{#1}\enspace}
\newcommand{\secref}[1]{\hyperref[#1]{Section~\ref*{#1}}}
\newcommand{\thmref}[1]{\hyperref[#1]{Theorem~\ref*{#1}}}
\newcommand{\lemref}[1]{\hyperref[#1]{Lemma~\ref*{#1}}}
\newcommand{\figref}[1]{\hyperref[#1]{Figure~\ref*{#1}}}
\newcommand{\eqn}[1]{\hyperref[#1]{(\ref*{#1})}}
\newcommand{\arxiv}[1]{\href{https://arxiv.org/abs/#1}{arXiv:#1}}
\newcommand{\paper}[2]{\href{https://doi.org/#1}{#2}}
\tikzset{
  flowarr/.style={draw=graphline,line width=.65pt,-{Stealth[length=2.1mm]}},
  point/.style={circle,draw=graphline,fill=white,minimum size=6.5mm,inner sep=0pt},
  term/.style={point,fill=inkblue!13,draw=inkblue,thick},
  edge/.style={draw=graphline,line width=.72pt},
  root/.style={term,minimum size=7.2mm},
  port/.style={rectangle,inner sep=0pt,draw=graphline,fill=white,minimum size=3.5mm},
  twin/.style={point,fill=inkblue!12,draw=inkblue,minimum size=4.4mm},
  both/.style={draw=graphline,line width=.55pt,{Stealth[length=1.55mm]}-{Stealth[length=1.55mm]}},
  contact/.style={draw=inkblue,line width=.85pt,-{Stealth[length=1.8mm]}}
}

\begin{document}
\begin{center}
  {\LARGE\bfseries \papertitle\par}
  \ifx\authorblock\empty\else\vspace{5mm}{\large\authorblock\par}\fi
\end{center}
\pdfbookmark[1]{Abstract}{abstract}
\begin{abstract}
A multicut-mimicking network preserves the minimum number of edges
needed to separate any prescribed set of terminal pairs in a graph.
Wahlstr\"om (2022) asked whether such networks of size polynomial in the
total terminal degree $\kappa$ exist and can be constructed efficiently.
We answer both questions affirmatively. For every undirected unweighted graph, we construct in
deterministic polynomial time a network with at most $\kappa^6+\kappa$
edges, improving the previous quasipolynomial bound.

A threshold version of the construction yields deterministic
kernels for two important cut problems. For \EMC\ with deletion budget $k$, we obtain a kernel with
$O(k^6)$ vertices and edges. This improves the previous $k^{O(\log k)}$
bound and resolves a longstanding open problem for an unrestricted
number of terminals. For \EMult\ with $r$ terminal pairs, we
obtain a kernel with $O(r^5 k^6)$ vertices and edges, answering a
question of  Cygan, Kratsch, Pilipczuk, Pilipczuk, and Wahlstr\"om (2014). Independently of
the network construction, we also show by direct reductions that \EMC\
parameterized by $k$ and \EMult\ parameterized by $k+r$ are
equivalent with respect to polynomial kernelization.
\end{abstract}

\section{Introduction}\label{sec:intro}

Given a network and a set of terminals in the network, we wish to compress this network while preserving the minimum number of edges needed to separate the terminals. This problem is the \textit{edge multicut-mimicking network} problem, and it has important applications in graph cut problems. The formal definition of this problem is as follows.
Let $G=(V,E)$ be an undirected unweighted graph with terminals
$T\subseteq V$. For a partition $\Part$ of $T$, a \emph{$\Part$-cut}
is an edge set $F$ such that no component of $G-F$ contains terminals
from distinct parts. Terminals in the same part need not be connected.
Let $\lambda_G(\Part)$ denote the minimum size of a $\Part$-cut.

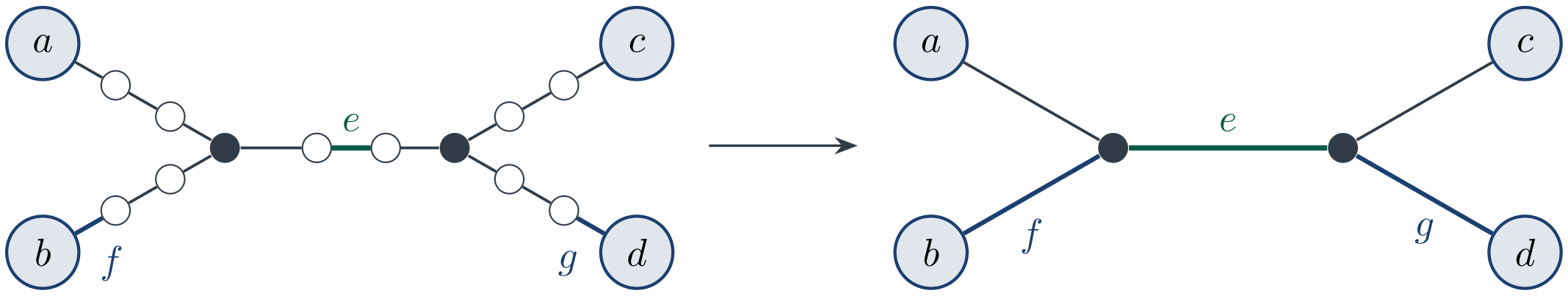
\begin{figure}[!htb]
\centering
\begin{tikzpicture}[font=\small,x=1cm,y=1cm,
  knot/.style={circle,fill=graphline,inner sep=0pt,minimum size=2.7mm},
  split/.style={circle,draw=graphline,fill=white,inner sep=0pt,minimum size=2.6mm},
  one/.style={draw=inkgreen,line width=1.35pt},
  two/.style={draw=inkblue,line width=1.15pt}]
  \foreach \s/\shiftx in {1/0,2/8}{
    \begin{scope}[xshift=\shiftx cm]
      \node[term] (a\s) at (0, .94) {$a$};
      \node[term] (b\s) at (0,-.94) {$b$};
      \node[term] (c\s) at (5.35,.94) {$c$};
      \node[term] (d\s) at (5.35,-.94) {$d$};
      \node[knot] (u\s) at (1.64,0) {};
      \node[knot] (v\s) at (3.71,0) {};
    \end{scope}
  }
  \foreach \a/\b in {a/u,b/u,c/v,d/v,u/v}{
    \path (\a1.center) -- (\b1.center)
       node[split,pos=.40] (\a x) {} node[split,pos=.70] (\a y) {};
    \draw[edge] (\a1) -- (\a x) -- (\a y) -- (\b1);
  }
  \draw[one] (ux) -- node[above,inkgreen] {$e$} (uy);
  \draw[two] (b1) -- (bx) (d1) -- (dx);
  \node[inkblue] at (.62,-1.04) {$f$};
  \node[inkblue] at (4.73,-1.04) {$g$};
  \draw[edge] (a2)--(u2) (c2)--(v2);
  \draw[one] (u2)--node[above,inkgreen] {$e$}(v2);
  \draw[two] (b2)--node[below=2pt,inkblue] {$f$}(u2)
             (d2)--node[below=2pt,inkblue] {$g$}(v2);
  \draw[flowarr] (6,.02)--(7.34,.02);
  \node at (2.675,-1.65) {(a) Original tree, 15 edges};
  \node at (10.675,-1.65) {(b) Multicut-mimicking network, 5 edges};
\end{tikzpicture}
\caption{The original tree and its multicut-mimicking network have the same minimum cut values for every partition of $T=\{a,b,c,d\}$.}
\label{fig:network}
\end{figure}

\problemstatement{Edge Multicut-Mimicking Network}
{An undirected unweighted graph $G=(V,E)$ and a terminal set $T\subseteq V$.}
{The total terminal degree $\kappa=\sum_{t\in T}\deg_G(t)$.}
{Output}
{An undirected unweighted multigraph $H$ containing $T$, with
$\kappa^{O(1)}$ edges, such that $\lambda_H(\Part)=\lambda_G(\Part)$
for every partition $\Part$ of $T$.}
We call such a graph $H$ a \emph{multicut-mimicking network} for $(G,T)$.
In \figref{fig:network}, a tree with 15 edges has a multicut-mimicking
network with just 5 edges on the same terminal set $T=\{a,b,c,d\}$.

You may wonder why we measure the size of the network by $\kappa$. Even for bipartitions
of $T$~\cite{hagerup,krauthgamer}, exact preservation can require
exponential size in $|T|$ on weighted planar graphs~\cite{karpov}.
So we turn to consider the total terminal degree $\kappa$.
For unweighted graphs, Wahlstr\"om~\cite{wahlstrom} proved that
$\kappa^{O(\log\kappa)}$ edges suffice for all partitions. He asked
whether polynomial-size networks exist and can be constructed
efficiently. Eiben, Sharma, and Wahlstr\"om~\cite{eiben} recently
reiterated this question. We answer both parts affirmatively.

\begin{theorem}\label{thm:network}
For every undirected unweighted graph $G$ with terminals $T$ of total
degree $\kappa$, a multicut-mimicking network with at most
$\kappa^6+\kappa$ edges can be constructed in deterministic polynomial
time by contracting edges between nonterminals and discarding loops
and isolated nonterminals.
\end{theorem}

In particular, we can find a single set $Z\subseteq E(G)$ of size at
most $\kappa^6+\kappa$ that contains a minimum $\Part$-cut for each
partition $\Part$. Take $Z$ to be the edges surviving the contractions
and lift a minimum cut of the network back to these edges.
The choice of the cut inside $Z$ may depend on $\Part$.

This one graph also preserves the optimum when the input specifies
only \emph{some} pairs of terminals to separate. Indeed, the minimum
cost is the least $\lambda_G(\Part)$ over partitions placing each
specified pair in different parts~\cite{wahlstrom}. The number of
partitions can be exponential even for two parts. Our algorithm never
enumerates them.

\subsection{Polynomial Kernels for Two Cut Problems}\label{sec:applications}
We use the same construction to obtain polynomial kernels for \EMC\ and \EMult.
A \emph{kernelization} converts an instance in polynomial time into an
equivalent instance of the same problem, called a \emph{kernel}.
For a polynomial kernel, both the output size and the new parameter are
bounded by a polynomial in the original parameter.
We first consider the partition of $T$ into singletons.

\problemstatement{Edge Multiway Cut}
{An undirected unweighted graph $G=(V,E)$, terminals $T\subseteq V$, and an integer $k\ge0$.}
{The deletion budget $k$.}
{Question}
{Is there a set $F\subseteq E$ with $|F|\le k$ such that each component
of $G-F$ contains at most one terminal?}

For two terminals, a single maximum-flow computation suffices.
The problem is NP-hard already for three terminals~\cite{dahlhaus}.
Polynomial kernels were known for a fixed number of terminals~\cite{kw,koana}
and for planar graphs~\cite{planar}. In general, the number of terminals
can grow with $k$. A star with $k+1$ terminal leaves has optimum $k$.

Kratsch and Wahlstr\"om~\cite[Section~4.13]{dagstuhl} asked whether
\EMC\ admits a polynomial kernel in $k$ alone. The question recurs
in~\cite{planar,wahlstrom,jansen}. The previous best bound of
$k^{O(\log k)}$ follows from the work of Eiben, Sharma, and
Wahlstr\"om~\cite{eiben}. We obtain a polynomial bound with no
restriction on the number of terminals.

\begin{theorem}\label{thm:main}
\EMC\ admits a deterministic kernel with $O(k^6)$ vertices and edges.
The output is a simple unweighted graph with parameter $k'\le k$.
\end{theorem}

We next allow arbitrary pairs of vertices to be specified for separation.
We call each such pair a \emph{request} and write $\binom{V}{2}$ for
the set of unordered pairs of distinct vertices of $V$.

\problemstatement{Edge Multicut}
{An undirected unweighted graph $G=(V,E)$, a set $\dem\subseteq\binom{V}{2}$ of
$r$ terminal pairs, and an integer $k\ge0$.}
{The deletion budget $k$ plus the number of pairs $r$, i.e., $k+r$.}
{Question}
{Is there a set $F\subseteq E$ with $|F|\le k$ such that $s$ and $t$
belong to different components of $G-F$ for every $\{s,t\}\in\dem$?}

Cygan, Kratsch, Pilipczuk, Pilipczuk, and Wahlstr\"om~\cite{clique}
ruled out a polynomial kernel in $k$ alone unless
$\mathrm{NP}\subseteq\mathrm{coNP/poly}$. They asked whether this
lower bound persists when the number of pairs is also a parameter.
We answer their question for \EMult.

\begin{theorem}\label{thm:pairs}
\EMult\ admits a deterministic kernel with $O(r^5 k^6)$ vertices and edges.
\end{theorem}

Both kernels use a threshold version of the multicut-mimicking network
construction in \thmref{thm:network}. For each terminal partition, we
preserve the minimum cut value exactly if it is within the remaining
budget. If it exceeds the budget, we need only preserve that fact.

We also give direct reductions between the two problems, independent of
the network construction. They show how a polynomial kernel for either
problem yields one for the other.
A \emph{polynomial parameter transformation} is a polynomial-time
reduction that bounds the new parameter by a polynomial in the old one.

\begin{proposition}\label{prop:transfer}
There are polynomial parameter transformations in both directions
between \EMult\ parameterized by $k+r$ and \EMC\ parameterized by $k$.
The former admits a polynomial kernel if and only if the latter does.
\end{proposition}

\subsection{Technique Overview}\label{sec:overview}

Fix a terminal partition and an edge $e$ between nonterminals. We can
contract $e$ if some minimum cut for this partition avoids it. To build a
multicut-mimicking network, we need such a cut for \emph{each} partition.
The cut may depend on the partition. Following
Wahlstr\"om~\cite{wahlstrom}, we look for one edge to contract and
then repeat on the smaller graph. An edge is \emph{essential} for
a partition if every minimum cut for that partition contains it.

\step{One selection for all partitions.}
Set aside edges joining two terminals. Call the $D$ edges with exactly
one terminal endpoint \emph{contacts} and the remaining edges
\emph{internal}. The key point is that we select internal edges
\emph{without knowing the terminal endpoint of any contact}.
For any set $S$ of internal edges our algorithm selects at most $D^5$
edges of $S$ with the following guarantee.
\begin{quote}\itshape
For each partition for which $S$ contains an essential edge, the
selection meets every minimum cut for that partition.
\end{quote}
To see why forgetting the terminal endpoints helps, identify all
terminals in each part of a partition. This gives an instance of \EMC.
The nonterminal endpoints of the contacts stay the same, so the algorithm
makes the same selection for every partition. It therefore suffices to
prove the guarantee for \EMC.

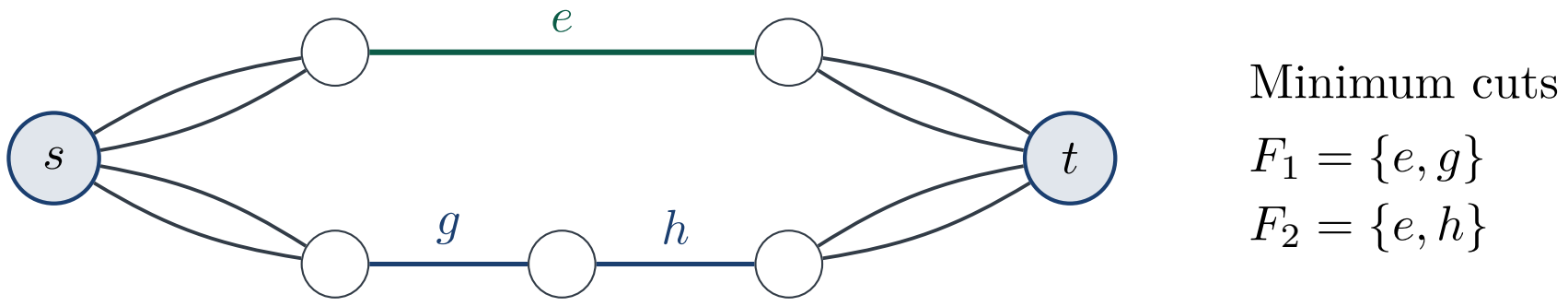
\begin{figure}[!htb]
\centering
\begin{tikzpicture}[x=1cm,y=1cm,font=\small,
   dot/.style={circle,draw=graphline,fill=white,inner sep=0pt,minimum size=4.8mm},
   forced/.style={draw=inkgreen,line width=1.15pt},
   option/.style={draw=inkblue,line width=.95pt}]
  \node[term] (s) at (0,0) {$s$};
  \node[term] (t) at (7.3,0) {$t$};
  \node[dot] (a) at (2.02,.76) {};
  \node[dot] (b) at (5.28,.76) {};
  \node[dot] (c) at (2.02,-.76) {};
  \node[dot] (d) at (3.65,-.76) {};
  \node[dot] (f) at (5.28,-.76) {};
  \foreach \p/\q in {s/a,s/c,b/t,f/t}{
     \draw[edge] (\p) to[bend left=11] (\q);
     \draw[edge] (\p) to[bend right=11] (\q);
  }
  \draw[forced] (a)--node[above,inkgreen] {$e$} (b);
  \draw[option] (c)--node[above,inkblue] {$g$} (d)--node[above,inkblue] {$h$} (f);
  \node[align=left,anchor=west] at (8.45,0)
    {Minimum cuts\\[3pt]$F_1=\{e,g\}$\\[2pt]$F_2=\{e,h\}$};
\end{tikzpicture}
\caption{The only essential edge is $e$. The set $\{g,h\}$ meets both
minimum cuts and misses $e$. Each of $g,h$ can be contracted separately,
but contracting both increases the optimum from two to three.}
\label{fig:choices}
\end{figure}

\step{From hitting minimum cuts to covering essential edges.}
In \figref{fig:choices} the selection $\{g,h\}$ meets every minimum
cut while missing the essential edge $e$. Remove $g,h$ from the set
of candidates but keep them in the graph. The next selection must
include $e$. The condition on $S$ is necessary. On a long path between
two terminals, every internal edge by itself gives a minimum cut.
Meeting every minimum cut would require an arbitrarily large set even
though $D=2$. No edge is essential on this path, so an empty selection
is sufficient.

Start with all internal edges in $S$. Make $D$ selections, each time
removing the selected edges from $S$.
Suppose an edge $e$ essential for some partition remains. Fix one
minimum cut for that partition. It contains $e$ as well as a different
selected edge from every round, so it has size at least $D+1$. But
deleting the $D$ contacts suffices. Hence $D^6$ marks cover all
internal edges that are essential for any partition. Whenever the
graph has more internal edges, we may contract any one unmarked edge.

\step{How to meet every minimum cut.}
We assign a block of columns to each internal edge. From the blocks
indexed by $S$, we choose a column basis and return the edges that
supply its columns. The number of rows bounds the number of selected
edges. The challenge is to show that these edges meet every minimum
cut whenever $S$ contains an essential edge.

Consider the partition into singletons. Fix a minimum cut $F$ and an
essential edge $e\in S$. We construct a
row that is nonzero on a column of $e$ and zero on all blocks
\emph{outside} $F$. If the basis used no edge of $F$, the row would
vanish on its entire span, including the column of $e$. The row may
depend on $F$ and $e$. The columns are fixed by the graph alone.
In particular, the algorithm needs neither $F$ nor the knowledge
that $e$ is essential.

\subsection{Why Five Dimensions Suffice}\label{sec:algebraoverview}

The separating row must distinguish an essential edge $e$ from
every edge outside a fixed minimum cut $F$. We first describe
the distinction in terms of the labels of the endpoints and
then explain how it can be detected by a matrix with $D^5$ rows.

\step{Representing the terminal labels.}
Label each component of $G-F$ by its terminal, using an arbitrary label
if it has none. Exactly the edges of $F$ join vertices with different
labels. Represent each terminal by a distinct line in $\Q^5$ and give
each vertex the line of its label. A nonterminal may enlarge its line
to a subspace. Charge an edge with endpoint spaces $U$ and $V$ the cost
\[
        d(U,V)=\dim U+\dim V-2\dim(U\cap V).
\]
The line assignment costs $2|F|$. Enlarging one endpoint line of a
crossing edge to the plane spanned by both lines reduces the cost of
that edge from two to one. Thus an edge can become cheaper, even
though its endpoints must retain their label lines.

To show that the total cost cannot decrease, we round all the spaces
to terminal labels simultaneously. Edges of cost at least two may
always be cut. Edges of cost zero join identical spaces, so we give
their endpoints the same label. The only difficulty arises when one
space contains the other and their dimensions differ by one. For
these pairs the labels must agree with probability at least one half.
We give such a rounding in dimension five.

At equality, the spaces at the ends of every essential edge have zero
intersection. Prescribing any common nonzero direction at both ends
therefore increases the minimum cost. For an edge outside $F$, the
common label line is already present.

\step{From subspaces to columns.}
We express the extra cost of prescribing a direction as a rank increase.
We build a digraph with one root per contact. The $D$ root rows of an
inverse matrix on this digraph supply a list of columns for each vertex.
Prescribing a direction $n$ at a vertex adds one column with blocks
$n[1]a,\ldots,n[5]a$ for each $a$ on its list. Using the subspace characterization of
noncommutative rank, we prove that the rank equals $D$ plus the minimum
cost of extending the prescribed spaces.

A new column preserves the rank precisely when every row annihilating
the old matrix also annihilates the new column. The conditions are
linear in $n$. We show how to express them as equations over $\Q$. For an edge outside
$F$ the common solution space contains the label line. For an essential
edge it is zero, so five equations have independent coefficient vectors.

The determinant of those five coefficient vectors is nonzero for $e$.
For any edge outside $F$, every such determinant vanishes because
all the coefficient vectors are orthogonal to the same label line.
We use five copies of the construction to expand this determinant.
The resulting row acts on columns whose
coordinates are indexed by ordered five-tuples of contacts. These columns
have $D^5$ entries and are independent of the terminal endpoints of the
contacts.
Only the proof uses an optimal labeling and randomized rounding. The
algorithm uses the graph and deterministic rank computations
due to Arvind, Chatterjee, and Mukhopadhyay~\cite{arvind}.

\step{One reduction, three applications.}
After $K$ rounds, the same counting argument covers all essential
internal edges for every partition of optimum at most $K$. This gives
a bound of $KD^5+D$ edges. For the multicut-mimicking network
of \thmref{thm:network}, we take $K=D$. For both kernels, $K$ is the
remaining deletion budget. Minimum isolating cuts give $D\le 2K$
for \EMC. For \EMult\ we obtain
$D\le 2r(k+1)$ by attaching a new terminal to each distinct request
endpoint with $k+1$ parallel edges. Note that the direct reduction in
\propref{prop:transfer} gives a budget of $O(kr^2)$, so applying
\thmref{thm:main} would give the weaker bound of $O(r^{12} k^6)$ for \EMult.

\subsection{Related Work}\label{sec:related}

\step{Multicut-mimicking networks.}
Classical mimicking networks preserve bipartition values
exactly~\cite{hagerup,krauthgamer}. Other work preserves these values up
to a threshold~\cite{chalermsook,liu}. For a fixed number of parts,
representative sets~\cite{fomin,kw} give polynomial size in $\kappa$
with an exponent depending on the number of parts.

For arbitrary partitions, Wahlstr\"om~\cite{wahlstrom} gave a randomized
polynomial-time construction with $\kappa^{O(\log^3\kappa)}$ edges.
The approximation algorithm of Anand, Lee, Li, and
Saranurak~\cite[Theorem~1.10 in the full version]{anand} improved the
bound to $\kappa^{O(\log^2\kappa)}$. Eiben, Sharma, and
Wahlstr\"om~\cite[Theorem~1.2]{eiben} gave a deterministic construction
of size $|T|^{O(1)}c^{O(\log c)}$ for hyperedge cuts up to a threshold
$c$. For graphs one can discard isolated terminals temporarily and take
$c=\kappa$, since deleting all edges incident with terminals separates them.

To find a contractible edge, Wahlstr\"om~\cite{wahlstrom} either
decomposes the graph along a sparse cut or uses representative sets
to mark edges in a well-connected graph. Our selection lemma applies
to the entire graph, with a bound independent of its expansion and
the number of parts.

\step{Kernelization for vertex deletion.}
In \VMC\ we delete at most $k$ nonterminals.
For a fixed number $s$ of terminals, Kratsch and Wahlstr\"om~\cite{kw}
gave a randomized kernel with $O(k^{s+1})$ vertices. A deterministic
polynomial kernel follows from the work of Koana and Kumabe~\cite{koana}.
Jansen, Pilipczuk, and van Leeuwen~\cite{jansenplanar} obtained a deterministic
polynomial kernel on planar graphs. When terminals may also be deleted,
a randomized kernel with $O(k^3)$ vertices is known~\cite{kw}.

For undeletable terminals, Eiben, Sharma, and Wahlstr\"om~\cite[Theorems~1.3 and~1.4]{eiben}
gave deterministic kernels of size $k^{O(\log k)}$ for \VMC\ and
$r^{O(1)}k^{O(\log k)}$ for \textsc{Vertex Multicut} with $r$ terminal pairs.
To obtain the latter bound for \EMult, represent edges by deletable
vertices as in \secref{sec:both}, keep the same $r$ requests, and reduce
the resulting kernel back to \EMult.

\step{Parameterized algorithms.}
Xiao~\cite{xiao} used farthest minimum isolating cuts in an
$O^*(2^k)$-time algorithm for \EMC, where $O^*$ suppresses factors
polynomial in the input size. Cao, Chen, and Fan~\cite{cao} improved the
running time to $O^*(1.84^k)$. Our reduction uses inclusion-smallest
minimum isolating sides, fixed in every optimal labeling.
Li and Panigrahi~\cite{li} showed how to find isolating cuts with
$O(\log |T|)$ maximum-flow computations in total.
Marx~\cite{marx} used important separators to show that \VMC\ is
fixed-parameter tractable. Cygan and coauthors~\cite{cygan} gave an $O^*(2^k)$-time algorithm.

Bousquet, Daligault, and Thomass\'e~\cite{bousquet} and, independently,
Marx and Razgon~\cite{razgon} showed that on undirected graphs both
\EMult\ and \textsc{Vertex Multicut} are fixed-parameter tractable
with respect to $k$ alone. For the same parameter, \textsc{Directed Multicut}
is $\mathrm{W}[1]$-hard~\cite{razgon}, even for four terminal
pairs~\cite{directedmulticut}.

\step{Approximation and planar graphs.}
The weighted version of \EMC\ models communication costs in processor
assignment~\cite{dahlhaus}. Related graph-cut formulations occur in
image labeling and metric labeling~\cite{boykov,kleinberg}. The
isolating-cut algorithm of~\cite{dahlhaus} has approximation ratio
$2-2/|T|$. Rounding the simplex relaxation of C\u{a}linescu, Karloff,
and Rabani~\cite{ckr} led to approximation ratios of $1.2965$~\cite{sharma}
and $1.2787$~\cite{brakensiek}. On planar graphs there is an
$n^{O(\sqrt{|T|})}$-time exact algorithm~\cite{klein} and a polynomial-time
approximation scheme~\cite{bateni}. Even the unit-cost problem remains
NP-complete on planar graphs of maximum degree three~\cite{johnson}.

\subsection{Organization}
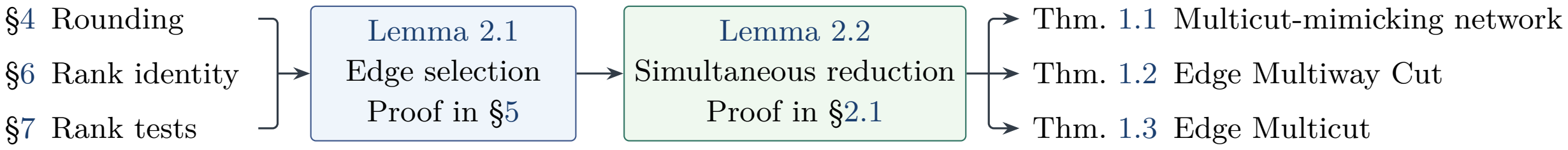
\begin{figure}[!htb]
\centering
\begin{tikzpicture}[x=.91cm,y=1cm,font=\footnotesize,
    item/.style={anchor=base west,inner sep=0pt},
    result/.style={rounded corners=1.5pt,inner sep=3pt,align=center,
      minimum height=1.40cm,minimum width=2.75cm,draw=navyedge,fill=softblue},
    pathline/.style={draw=graphline,line width=.60pt,rounded corners=1.5pt},
    toresult/.style={pathline,-{Stealth[length=1.75mm]}}]
  \node[item] at (0,.47) {\S\ref{sec:round}\enspace Rounding};
  \node[item] at (0,-.10) {\S\ref{sec:identity}\enspace Rank identity};
  \node[item] at (0,-.67) {\S\ref{sec:queries}\enspace Rank tests};
  \node[result] (sel) at (5.01,0)
    {\lemref{lem:select}\\[1pt]Edge selection\\[1pt]{\footnotesize Proof in \S\ref{sec:algorithm}}};
  \node[result,minimum width=3.5cm,fill=softgreen,draw=inkgreen!85] (red) at (9.02,0)
    {\lemref{lem:mark}\\[1pt]Simultaneous reduction\\[1pt]{\footnotesize Proof in \S\ref{sec:mark}}};
  \draw[pathline] (2.90,.57) -- (3.12,.57) -- (3.12,-.57) -- (2.90,-.57);
  \draw[toresult] (3.12,0) -- (sel.west);
  \draw[toresult] (sel.east) -- (red.west);
  \draw[toresult] (red.east) -- (11.58,0);
  \draw[toresult] (11.23,0) |- (11.58,.57);
  \draw[toresult] (11.23,0) |- (11.58,-.57);
  \node[item] at (11.72,.47) {Thm.~\ref{thm:network}\enspace Multicut-mimicking network};
  \node[item] at (11.72,-.10) {Thm.~\ref{thm:main}\enspace Edge Multiway Cut};
  \node[item] at (11.72,-.67) {Thm.~\ref{thm:pairs}\enspace Edge Multicut};
\end{tikzpicture}
\caption{Proof dependencies for Theorems~\ref{thm:network}--\ref{thm:pairs}.}
\label{fig:dependencies}
\end{figure}

As \figref{fig:dependencies} shows, \lemref{lem:mark} yields the
multicut-mimicking network (Theorem~\ref{thm:network}) in \secref{sec:finish} and both kernels (Theorem~\ref{thm:main} and Theorem~\ref{thm:pairs})
in \secref{sec:kernels}.
\secref{sec:algorithm} proves \lemref{lem:select} using results from
Sections~\ref{sec:round}, \ref{sec:identity}, and~\ref{sec:queries}.
\secref{sec:transfer} proves \propref{prop:transfer} by direct reductions
and can be read independently.

\section{A Unified Reduction for Terminal Cuts}\label{sec:kernel}

Theorems~\ref{thm:network}--\ref{thm:pairs} use a common reduction
(\lemref{lem:mark}). Given a threshold $K$, it preserves every cut
value $\lambda_G(\Part)\le K$ exactly and keeps larger values above $K$.
For the multicut-mimicking network in \secref{sec:finish}, we choose $K$
large enough to cover every minimum cut value. For both kernels in
\secref{sec:kernels}, we take $K$ to be the remaining deletion budget.

Edges have unit cost. We keep parallel edges distinct and discard loops.
For now, assume that no two terminals are adjacent. The $D\ge1$ edges
incident with terminals are \emph{contacts}. All others are \emph{internal}.
The reduction leaves at most $KD^5+D$ edges (Table~\ref{tab:applications}).

\step{Cuts and labels.}
For a partition $\Part$, label each vertex by a part of $\Part$ and each
terminal by its own part. Edges whose endpoints have different labels
are \emph{crossing edges}. They form a $\Part$-cut. Conversely, given a
$\Part$-cut $F$, label each component of $G-F$ by the part containing
its terminals, or arbitrarily if it has none. The crossing edges form
a subset of $F$, with equality whenever $F$ is minimum.

For the partition into singletons, such a labeling is a map $f:V\to T$
fixing $T$ pointwise. Write $F_f=\{uv\in E:f(u)\ne f(v)\}$ and
$\opt=\min_f |F_f|$. Unless specified otherwise, minimum cuts and
essential edges refer to this partition.

\step{Safe contraction.}
Contracting an internal edge $uv$ restricts labelings to $f(u)=f(v)$
and preserves their costs. Thus for each partition the optimum increases
strictly if and only if $uv$ is \emph{essential}, meaning that every
minimum cut for that partition contains it.

\subsection{Selecting and Marking Internal Edges}\label{sec:mark}

Let $E_{\mathrm{int}}$ denote the internal edges. To find a safe
contraction we use the following lemma, proved in
Sections~\ref{sec:round}--\ref{sec:queries}.

\begin{lemma}[Edge selection]\label{lem:select}
Let $G$ have $D\ge 1$ contacts and no edges between terminals. Given
$S\subseteq E_{\mathrm{int}}$, a deterministic polynomial-time algorithm
selects a set $B\subseteq S$ with $|B|\le D^5$ such that
\[
 \text{if $S$ contains an essential edge, then }
                 B\cap F\ne\varnothing
           \quad\text{for every minimum multiway cut $F$.}
\]
The algorithm uses only the graph on nonterminals and the list of
nonterminal endpoints of the $D$ contacts, with repetitions.
\end{lemma}

Since the algorithm ignores the terminal endpoints, one selection works for all partitions.

\begin{lemma}[Simultaneous reduction]\label{lem:mark}
For a graph $G$ as in \lemref{lem:select} and an integer $K\ge1$, we
can contract internal edges in deterministic polynomial time to obtain
a graph $H$ with at most $KD^5+D$ edges such that, for every partition
$\Part$ of $T$,
\begin{equation}\label{eq:allpart}
  \min\{\lambda_H(\Part),K+1\}=\min\{\lambda_G(\Part),K+1\}.
\end{equation}
\end{lemma}

\begin{figure}[!htb]
\centering
\begin{tikzpicture}[font=\small,x=1cm,y=1cm,
    box/.style={draw=graphline!85,rounded corners=1.5pt,align=center,
        minimum height=1.60cm,minimum width=3.13cm,inner xsep=4pt,inner ysep=4pt},
    choose/.style={draw=navyedge,fill=softblue},
    next/.style={draw=inkgreen!75,fill=softgreen}]
  \node[box,next] (graph) at (0,0) {Current graph\\$m>KD^5$\\$S=E_{\mathrm{int}}$};
  \node[box,choose] (sel) at (4.16,0) {Select $B\subseteq S$\\by \lemref{lem:select}\\$|B|\le D^5$};
  \node[box,choose] (mark) at (8.34,0) {Mark $B$\\$S\gets S\setminus B$\\$|S|\ge m-KD^5$};
  \node[box,next] (contract) at (12.57,0) {Contract one\\edge of $S$\\$K,D$ unchanged};
  \draw[flowarr] (graph)--(sel);
  \draw[flowarr] (sel)--(mark);
  \draw[flowarr] (mark)--(contract);
  \draw[flowarr,draw=navyedge] (mark.north)--++(0,.57)
    -| node[pos=.25,above,inkblue] {Up to $K$ selections in the same graph} (sel.north);
  \draw[flowarr,draw=inkgreen] (contract.south)--++(0,-.52)
    -| node[pos=.25,below,inkgreen] {Recount the internal edges and discard all marks} (graph.south);
\end{tikzpicture}
\caption{One contraction. Here $m$ counts internal edges. Only $S$ changes in the inner loop.}
\label{fig:framework}
\end{figure}
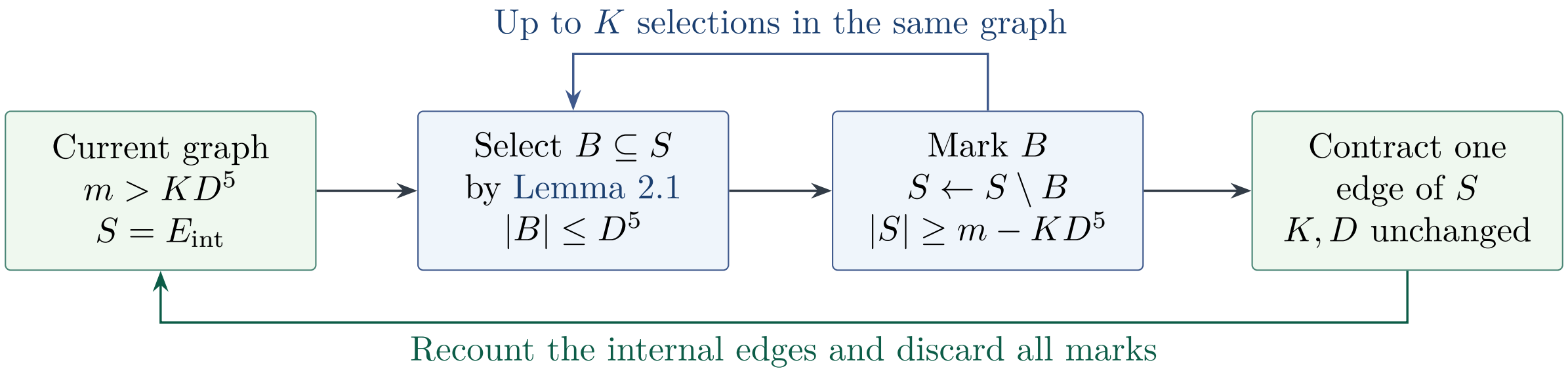

\begin{proof}
Start with $S=E_{\mathrm{int}}$ as in \figref{fig:framework}.
In each of at most $K$ rounds, apply
\lemref{lem:select} to $S$, mark the selected set $B_j$, and remove it
from $S$. Stop early if $B_j=\varnothing$. This marks at most $KD^5$
edges. We claim that for every partition of optimum at most $K$, the
marks include all internal edges common to its minimum cuts.

Fix such a partition $\Part$. For the analysis, identify the terminals
in each part. A labeling for $\Part$ in $G$ is precisely a labeling
for the singleton partition after identification, with the same crossing
edges. The internal edges are unchanged, and each contact keeps its
index and nonterminal endpoint. Thus in each round \lemref{lem:select}
returns the same set with or without identification.

Suppose an essential internal edge $e$ of the identified graph remains
unmarked. Fix a minimum cut $F$ of that graph. As $e$ was available in
every round, every $B_j$ meets $F$, so we completed all $K$ rounds.
The disjoint sets $B_j$ all miss $e\in F$, giving the contradiction
\[
      K\ \ge\ |F|\ \ge\ 1+\sum_{j=1}^K |B_j\cap F|\ \ge\ K+1 .
\]

Whenever more than $KD^5$ internal edges remain, contract one unmarked
edge and repeat with fresh marks. For each partition of optimum at
most $K$, some minimum cut avoids that edge. This cut may depend on the
partition. Larger optima cannot decrease under contraction. Thus each
step preserves \eqn{eq:allpart} and leaves $D$ unchanged. Every nonempty
round removes a candidate and every contraction removes an edge,
so the running time is polynomial even for binary $K$.
\end{proof}

\begin{table}[!htb]
\centering
\small
\renewcommand{\arraystretch}{1.26}
\begin{tabular*}{\linewidth}{@{\extracolsep{\fill}}llccc@{}}
\hline
Result & Application & Contacts $D$ & Threshold $K$ & Edge bound\\
\hline
\thmref{thm:network} & Multicut-mimicking network & $\le\kappa$ & $D$ & $\kappa^6+\kappa$\\
\thmref{thm:main} & \EMC & $\le 2K$ & $\le k$ & $O(k^6)$\\
\thmref{thm:pairs} & \EMult & $\le 2r(k+1)$ & $k$ & $O(r^5 k^6)$\\
\hline
\end{tabular*}
\caption{Three applications of \lemref{lem:mark}. The bound $KD^5+D$
applies before restoring edges between terminals in the network or
subdividing parallel edges in the kernels.}
\label{tab:applications}
\end{table}

\subsection{Multicut-Mimicking Networks}\label{sec:finish}

\begin{proof}[Proof of \thmref{thm:network}]
Set aside the set $J$ of edges between terminals, leaving
$D=\kappa-2|J|$ contacts. Deleting all contacts
separates every pair of terminals in $G-J$. Hence $\lambda_{G-J}(\Part)
\le D$ for every partition $\Part$. For $D\ge1$ use \lemref{lem:mark}
with $K=D$. This preserves every value exactly. For $D=0$ contract each
nonterminal component to a single isolated vertex and discard it.

For each partition $\Part$, let $J_{\Part}$ be the edges of $J$
joining distinct parts. Every $\Part$-cut contains $J_{\Part}$.
The other edges of $J$ join terminals in the same part, so adding
them back cannot connect two parts. Hence
\[
              \lambda_G(\Part)=|J_{\Part}|+\lambda_{G-J}(\Part).
\]
Reinserting $J$ therefore preserves all values. We retain every terminal,
including isolated ones. At most $D^6+D+|J|\le\kappa^6+\kappa$ edges
remain, and the algorithm never enumerates the partitions.
\end{proof}

The network also preserves the minimum multicut value for every set
of terminal pairs, as follows from \eqn{eq:demands} in \secref{sec:pairs}.

\section{Polynomial Kernels}\label{sec:kernels}

For both kernels we apply \lemref{lem:mark} with $K$ equal to the
remaining deletion budget (Table~\ref{tab:applications}). It remains
to bound $D$. Even a single bridge can separate two terminals of
arbitrarily large degree. For \EMC\ we contract minimum isolating sides.
For \EMult\ we introduce a new terminal for each distinct request endpoint.

\subsection{Edge Multiway Cut}\label{sec:preprocess}

For $A\subseteq V$, let $\delta(A)$ be the set of edges with exactly
one endpoint in $A$. An \emph{isolating side} for $i\in T$ contains $i$
and no other terminal. A minimum isolating side minimizes $|\delta(A)|$
over all such sets $A$.

\begin{lemma}\label{lem:pre}
In deterministic polynomial time we can decide the instance or obtain
an equivalent graph with no edges between terminals, budget $1\le K\le k$,
and $1\le D\le 2K$ contacts.
\end{lemma}

\begin{proof}
Discard components with at most one terminal, returning \YES\ if none
remain. For each $i\in T$, merge the other terminals in its component
into a sink and compute a maximum flow from $i$. The vertices reachable
from $i$ in the residual graph form a connected minimum isolating side
$A_i$. Every minimum cut from $i$ to the sink has $A_i$ on its source
side. Thus $A_i$ is contained in every minimum isolating side of $i$.

\step{Every optimal labeling assigns label $i$ to all of $A_i$.}
Fix an optimal labeling $f$ and put $W=\{v\in A_i:f(v)=i\}$. Then $W$
is an isolating side. Assigning label $i$ to all of $A_i\setminus W$
removes every crossing edge between $A_i\setminus W$ and $W$. New crossing
edges can only join $A_i\setminus W$ to $V\setminus A_i$. The cost increases by at most
\[
 |E(A_i\setminus W,V\setminus A_i)|-|E(A_i\setminus W,W)|
   =|\delta(A_i)|-|\delta(W)| ,
\]
where $E(A,B)$ denotes the edges between disjoint sets $A$ and $B$.
If $W\subsetneq A_i$, this quantity is negative by the choice of $A_i$.
Thus every vertex of $A_i$ has label $i$. Applying this to all terminals
in one optimal labeling proves that the sides are disjoint. Contracting
each $A_i$ to $i$ preserves $\opt$. The choice of side matters. On an
$s$--$t$ path every proper prefix is a minimum isolating side of $s$,
but only $s$ itself has label $s$ in every optimum.

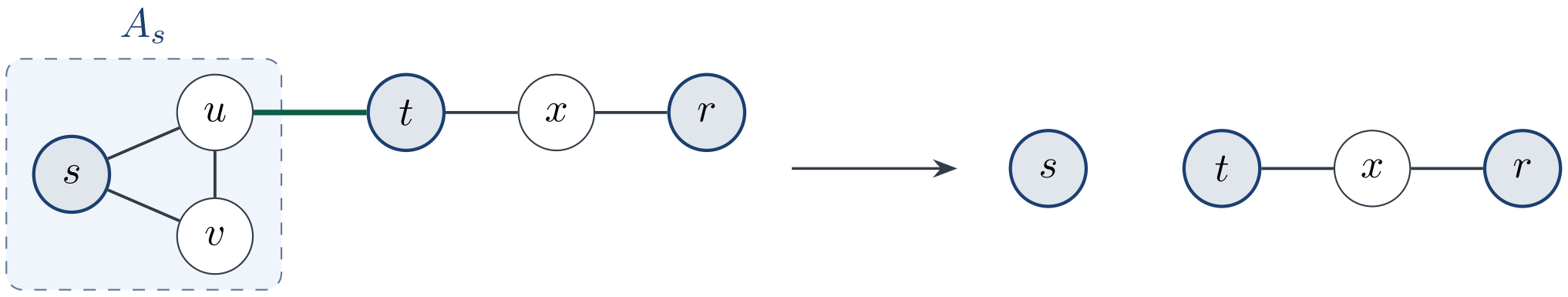
\begin{figure}[!htb]
\centering
\begin{tikzpicture}[font=\small,x=1cm,y=1cm]
  \draw[dashed,rounded corners=4pt,fill=softblue,draw=inkblue!70]
    (-.56,-.99) rectangle (1.8,.99);
  \node[above,text=inkblue] at (.62,.99) {$A_s$};
  \node[term] (s) at (0,0) {$s$};
  \node[point] (u) at (1.23,.53) {$u$};
  \node[point] (v) at (1.23,-.53) {$v$};
  \node[term] (t) at (2.87,.53) {$t$};
  \node[point] (x) at (4.16,.53) {$x$};
  \node[term] (r) at (5.45,.53) {$r$};
  \draw[edge] (s)--(u)--(v)--(s) (t)--(x)--(r);
  \draw[line width=1.35pt,inkgreen] (u)--(t);
  \draw[flowarr] (6.18,.05)--(7.6,.05);
  \node[term] (sn) at (8.38,.05) {$s$};
  \node[term] (tn) at (9.87,.05) {$t$};
  \node[point] (xn) at (11.16,.05) {$x$};
  \node[term] (rn) at (12.45,.05) {$r$};
  \draw[edge] (tn)--(xn)--(rn);
  \node at (2.52,-1.37) {(a) Before contraction, $k=2$};
  \node at (10.42,-1.37) {(b) After deleting $st$, $K=1$, $D=2$};
\end{tikzpicture}
\caption{Contracting $A_s$ turns $ut$ into $st$. Both endpoints are terminals
(shaded), so every feasible cut contains $st$. Deleting it leaves two
contacts, $tx$ and $xr$, and an isolated terminal $s$, which can be discarded.}
\label{fig:isolate}
\end{figure}

\step{Counting contacts.}
Let $\Lambda=\sum_{i\in T}|\delta(A_i)|$. Every label class is an isolating
side, and summing the boundaries of the classes counts each crossing edge
twice. Hence $\Lambda\le 2\opt$. Return \NO\ if $\Lambda>2k$. After
contraction, delete the $p$ edges between terminals and set $K=k-p$.
Every such edge must be cut. Each is counted twice in $\Lambda$ and
each contact once
(\figref{fig:isolate}). Thus $2p\le\Lambda$. After discarding components
with at most one terminal,
\begin{equation}\label{eq:budget}
 D\le\Lambda-2p\le 2(k-p)=2K .
\end{equation}
If $D=0$, return \YES. Otherwise $K\ge 1$ and the claimed bounds hold.
\end{proof}

\begin{proof}[Proof of \thmref{thm:main}]
Apply \lemref{lem:pre}. If it decides the instance, return a fixed
instance with budget zero, using a single terminal for \YES\ and two
adjacent terminals for \NO. Otherwise we have $1\le K\le k$ and
$D\le2K$. Apply \lemref{lem:mark} with this $K$. For the partition
into singletons, \eqn{eq:allpart} preserves the answer. Let $H$ be the
resulting graph. Counting parallel edges separately, we obtain
\[
           |E(H)|\le KD^5+D\le32K^6+2K\le32k^6+2k .
\]

Discard isolated vertices. In each parallel class of size at least two,
subdivide every edge once, using a distinct new nonterminal per edge.
For fixed labels at the original endpoints, the minimum cost on the new
path is zero if the labels agree and one otherwise. This preserves the
optimum and at most doubles the number of edges. The resulting simple
graph has $O(k^6)$ vertices and edges, and $k'=K\le k$. An explicit
encoding uses $O(k^6\log k)$ bits.
\end{proof}

\subsection{Edge Multicut}\label{sec:pairs}

We first explain why \lemref{lem:mark} applies to arbitrary requests.
For $\dem\subseteq\binom{T}{2}$, let $\mu_G(\dem)$ be the minimum number
of edges whose deletion separates every pair in $\dem$. A partition
$\Part$ \emph{separates} $\dem$ if the two ends of each requested pair
lie in distinct parts. As observed by Wahlstr\"om~\cite{wahlstrom},
\begin{equation}\label{eq:demands}
  \mu_G(\dem)=\min_{\Part\ \mathrm{separates}\ \dem}\lambda_G(\Part).
\end{equation}
The components left by a feasible multicut induce such a partition.
Conversely, every cut for such a partition separates all requested
pairs. Since taking a minimum commutes with truncation at $K+1$,
\eqn{eq:allpart} gives $\min\{\mu_H(\dem),K+1\}=\min\{\mu_G(\dem),K+1\}$.
Thus the same reduced graph preserves the answer for every set of
requests with budget $K$.

\begin{proof}[Proof of \thmref{thm:pairs}]
Use the terminal copies of Wahlstr\"om~\cite{wahlstrom}. We may assume
$1\le k\le |E|$ and $r\ge1$, since the other cases are immediate. For
each distinct endpoint $v$ of a requested pair, add a new terminal
$v'$ joined to $v$ by $k+1$ parallel edges. Only the new vertices are
terminals. Replace each pair $uv$ by $u'v'$. No cut of size at most $k$
can disconnect $v'$ from $v$, and any solution of the original instance
still works. The instances are equivalent.

There are $D\le 2r(k+1)$ contacts. Taking $K=D$ as in the
multicut-mimicking network construction would give an edge bound of
$D^6+D=O(r^6 k^6)$.
We apply \lemref{lem:mark} with $K=k$. This preserves the answer and
saves a factor of $r$ in the bound, since the reduced graph has at most
\[
                 kD^5+D=O(r^5 k^6)
\]
edges. Discard isolated nonterminals. At most $2r$ terminals remain,
including isolated ones. Subdivide parallel edges as in the proof of
\thmref{thm:main}. For any partition of the terminals, the cheapest
extension of a labeling to a subdivided edge has the original cost.
Thus \eqn{eq:demands} still applies. The graph is now simple, and both
the budget and the number of requests are unchanged.
\end{proof}

\section{A Five-Dimensional Representation of Terminal Labels}\label{sec:round}

We now begin the proof of \lemref{lem:select}. Throughout
Sections~\ref{sec:round}--\ref{sec:queries} we assume $D\ge1$, no edges
between terminals, and the partition into singletons. All spaces in
this section are over $\Q$.

\subsection{Extending a Terminal Labeling}

Fix a minimum cut $F$ and an optimal labeling $f$ with $F_f=F$.
We will allow the vertices to carry subspaces that contain the lines
representing their labels. At any edge outside $F$ the endpoint spaces
will have a common direction. We show that at an essential edge such a
common direction is impossible in every minimum-cost extension.

Index the terminals by distinct rational numbers $t_i$ and choose
\[
 n_i=(1,t_i,t_i^2,t_i^3,t_i^4)^\top,\qquad L_i=\Q n_i .
\]
By the Vandermonde determinant, every set of at most five of the $n_i$ is
linearly independent. For rational subspaces $U,V\subseteq\Q^5$, write
$d(U,V)=\dim U+\dim V-2\dim(U\cap V)$. For a collection of prescribed
subspaces $P=(P_v)_{v\notin T}$, define
\begin{equation}\label{eq:distance}
 \Phi(P)=
  \min_{\substack{U_i=L_i\ (i\in T)\\P_v\subseteq U_v\subseteq\Q^5\ (v\notin T)}}
  \ \sum_{uv\in E}d(U_u,U_v).
\end{equation}
We call $P_v$ the prescribed subspace at $v$. The space $U_v$ can be
any extension of $P_v$ within $\Q^5$, while terminal spaces are fixed.
The feasible set is nonempty, and the minimum is attained since the
objective takes only finitely many integer values.

We are interested in $P^f_v=L_{f(v)}$ for each nonterminal $v$.
Taking $U_v=L_{f(v)}$ at every vertex gives cost $2\opt$, since two
distinct lines are at distance two. The prescriptions are important.
For the star with $k+1$ terminal leaves in \secref{sec:intro}, assigning
the zero space to the center would cost only $k+1<2k$ when $k\ge2$.

\begin{lemma}\label{lem:round}
We have $\Phi(P^f)=2\opt$. For every minimizing assignment and every
essential internal edge $uv$, we have $U_u\cap U_v=\{0\}$.
\end{lemma}

\subsection{Rounding Subspaces to Labels}\label{sec:roundproof}

We prove \lemref{lem:round} by giving a joint distribution on labels for
all subspaces containing a terminal line. The line $L_i$ must always
receive label $i$. For any two spaces $U,V$ we require
\begin{equation}\label{eq:couple}
     \Pr[\text{$U$ and $V$ receive different labels}]
                    \le \tfrac{1}{2}d(U,V).
\end{equation}
Equal spaces get the same label, and the inequality is automatic for
$d(U,V)\ge 2$. Thus the only restriction is that nested spaces
differing by one dimension agree with probability at least $1/2$.

\step{Why a fifth dimension helps.}
The plane spanned by two label lines must pick each of the two labels
with probability $1/2$. Now take three label lines. Their span must agree
with at least $3/2$ of the three pairwise planes in expectation. It can
match at most two, and none if it chooses a label outside the triple.
Thus it chooses within the triple with probability at least $3/4$.

In $\Q^4$ the whole space is one dimension above each triple span,
so the two must agree with probability at least $1/2$. The whole space
must then pick a label from any given triple with probability at least
$3/4+1/2-1=1/4$. For five disjoint triples of labels in general position these
probabilities sum to more than one. This rules out \eqn{eq:couple} in
four dimensions for arbitrarily many labels. In $\Q^5$ there is room
for an intermediate step.

\begin{proof}[Proof of \lemref{lem:round}]
For a proper subspace $U$ in the assignment let
$\clist(U)=\{i\in T:L_i\subseteq U\}$. This list contains the prescribed
label. It has at most $\dim U$ elements by the independence of the
generators. Choose a uniformly random permutation of $T$ and, independently,
a uniform threshold $\theta$ in $\{0,1/4,1/2,3/4\}$. Use the same two
choices at every vertex. For a space $U$ put
\[
 \begin{array}{c|ccccc}
   \dim U & 1& 2& 3& 4& 5\\ \hline
   p(U) & 1 & (|\clist(U)|+2)/4 & |\clist(U)|/4 & 1/2 & 0 .
 \end{array}
\]
If $\theta<p(U)$, call $U$ active and choose the first label of its list
in the permutation. Otherwise give it a common temporary label. Finally
replace the temporary label everywhere by one fixed terminal label.
This last step can only decrease the number of crossing edges.
Every terminal keeps its own label.

The probabilities for a plane containing two label lines and a
three-dimensional space containing three label lines are $1$ and $3/4$,
respectively, as suggested by the preceding argument. Taking the
probability in dimension three proportional to the list size makes the
calculation for a plane inside such a space independent of the larger
list size.

\step{Cost of an edge.}
Suppose $d(U,V)=1$ and $U\subset V$. If $V$ is proper, write
$a=|\clist(U)|$ and $b=|\clist(V)|$. When both spaces are active, the
labels agree exactly when the first element of $\clist(V)$ belongs to
$\clist(U)$, an event of probability $a/b$. Before the final replacement,
the probability of disagreement is
\begin{equation}\label{eq:prob}
  \max\{p(U),p(V)\}-\min\{p(U),p(V)\}\frac{a}{b}.
\end{equation}
We check the four possible pairs of dimensions.
\begin{itemize}
\item For $(1,2)$ we have $a=1$ and $b\le2$. Thus \eqn{eq:prob} is
$1-p(V)/b\le1/2$.
\item For $(2,3)$ we have $p(U)\ge p(V)$. The larger list size
cancels, giving $(a+2)/4-(b/4)(a/b)=1/2$.
\item For $(3,4)$ both probabilities are at most $1/2$ if $a\le 2$.
If $a=3$, the disagreement probability is $3/4-3/(2b)\le3/8$ since
$b\le4$.
\item For $(4,5)$ only $U$ can be active, with probability $1/2$.
\end{itemize}

This proves \eqn{eq:couple}. If $\widehat f$ denotes the resulting
labeling, then for any feasible extension,
\[
     \opt\le \mathbb E |F_{\widehat f}|
       =\sum_{uv\in E}\Pr[\widehat f(u)\ne\widehat f(v)]
       \le \tfrac12\sum_{uv\in E} d(U_u,U_v).
\]
Together with the line assignment this gives $\Phi(P^f)=2\opt$.

\step{Equality at an essential edge.}
For a minimizer the expected cost is $\opt$. Each permutation and threshold
has positive probability. Hence \emph{every} outcome is optimal for
every fixed replacement of the temporary label.

Let $uv$ be essential. If either endpoint has activation probability less
than one, choose $\theta=3/4$. That endpoint receives the temporary label.
If the other endpoint is active, replace the temporary label by its label.
If both are inactive, they already agree. Either choice gives an optimal
labeling keeping $uv$, a contradiction. Both endpoints are thus always
active. Their lists are disjoint, since a common label could be put first
in the permutation.

An always-active space is a line with one listed generator or a plane
with two. Each is spanned by its list. The disjoint lists contain at
most four generators in total, all independent. Thus $U_u\cap U_v=\{0\}$.
\end{proof}

\section{Proof of the Edge Selection Lemma}\label{sec:algorithm}

We prove \lemref{lem:select} using two matrices. In the analysis,
a matrix $M(P)$ with $5D$ rows expresses the geometric property of
\lemref{lem:round} in terms of rank. \secref{sec:identity} proves
the identity that makes this possible. The algorithm selects a basis
from a second matrix with $D^5$ rows, built from the graph alone.
\secref{sec:queries} implements the rank tests for this second matrix.

\subsection{Encoding Subspace Distances by Rank}\label{sec:interface}

The free skew field $\F$ is the analogue of a rational function field
for noncommuting variables over $\Q$. Nonzero elements are invertible,
and rationals commute with all elements. Linear combinations of
columns have coefficients on the right.
Rows act on columns from the left. In particular, a row that vanishes
on a set of columns vanishes on their span.

Associate with each vertex $v$ a list $\A_v$ of columns in $\F^D$.
Given prescriptions $P$ as in \eqn{eq:distance}, put $P_i=L_i$ for each
terminal $i$. Choose a rational basis $\mathcal B_v$ of $P_v$. For each
vertex $v$, each $a\in\A_v$, and each $n\in\mathcal B_v$, include in
$M(P)$ the column
\[
        n\otimes a=
        \begin{pmatrix}n[1]a\\[-2pt]\vdots\\[-2pt]n[5]a\end{pmatrix}.
\]
The column span is unchanged if we replace any of the bases.
We use the following lemma to detect changes in $\Phi(P)$ by rank.
We defer the construction of the lists and the proof to \secref{sec:identity}.

\begin{lemma}[Rank identity]\label{lem:rank}
The graph alone determines lists $\A_v$ over $\F$ such that for
every choice of prescriptions,
\begin{equation}\label{eq:rank}
                   \rk_{\F} M(P)=D+\Phi(P).
\end{equation}
Each $\A_v$ has at most $2\deg(v)$ columns. In deterministic polynomial
time we can specify all lists by indices into the inverse of one linear
matrix of order $O(|E|)$. The matrix and all nonterminal lists use
only the internal edges and the nonterminal endpoints of the contacts.
\end{lemma}

Fix a minimum cut $F$ and an optimal labeling $f$ with $F=F_f$. Consider
an internal edge $e=uv$. Write $\A_e$ for the concatenation of $\A_u$
and $\A_v$, and $P^f[e,n]$ for the prescriptions obtained by adding
$\Q n$ to $P^f_u$ and $P^f_v$. The column span of $M(P^f[e,n])$ is obtained
by adjoining to $M=M(P^f)$ the columns $n\otimes a$ for $a\in\A_e$.

\subsection{Testing for a Common Direction}\label{sec:hyperplane}

The question is whether any nonzero rational direction can be added
without increasing the rank. Let $h$ be a row satisfying $hM=0$.
Split $h$ into five successive blocks of length $D$ and stack these
blocks to obtain a $5\times D$ matrix $B_h$. Multiplication by $h$ now
separates the choice of direction from that of the column, since
\[
               h(n\otimes a)=n^\top B_h a .
\]
For the edge $e$, collect all vectors obtained in this way into the set
\[
   \mathcal Y_e=\{B_h a:hM=0,\ a\in\A_e\}\subseteq\F^5 .
\]
We call $n$ a common normal to these vectors if $n\in\Q^5$ and
$n^\top y=0$ for every $y\in\mathcal Y_e$.

\begin{lemma}\label{lem:normal}
If $e\notin F$, the vectors in $\mathcal Y_e$ have a nonzero common
normal. If $e$ is essential, their only common normal is zero.
\end{lemma}
\begin{proof}
For $n\in\Q^5$, we have
\[
  n^\top y=0\ \text{for all } y\in\mathcal Y_e
       \quad\Longleftrightarrow\quad
  \rk_{\F}M(P^f[e,n])=\rk_{\F}M .
\]
Indeed, a column is in the span of $M$ exactly when every row annihilating
$M$ annihilates that column. For a column outside the span, extend a basis
of the span by that column and then to an ambient basis. The row reading
the added coordinate separates the column from the span.

If $e\notin F$, its common label direction changes neither prescription.
If $e$ is essential, adding any nonzero common direction excludes every
old minimizer by \lemref{lem:round}. Hence $\Phi$ strictly increases,
and so does the rank by \eqn{eq:rank}.
\end{proof}

An edge of $F$ need not be essential. On the path $s,u,v,t$ with
terminals $s,t$, take $F=\{uv\}$. Enlarging $L_s$ at $u$ to $L_s+L_t$
reduces the cost on $uv$ by one and raises it on $su$ by one.
Thus we can prescribe the common direction $n_t$ at $u,v$ without
increasing the rank, even though $uv\in F$.

If the vectors in $\mathcal Y_e$ had rational entries, \lemref{lem:normal} would
give five linearly independent vectors in $\mathcal Y_e$ for an essential
edge $e$. Over $\F$, even a single vector may have no nonzero rational
normal. For example, in two dimensions let $x$ be a free variable. Then
\[
       \begin{pmatrix}1\\x\end{pmatrix}
       = \begin{pmatrix}1\\0\end{pmatrix}1+
         \begin{pmatrix}0\\1\end{pmatrix}x .
\]
The two independent vectors we need occur as \emph{coefficients} in
this expression. The alternating product of two independent copies of
the original vector is $x^{(2)}-x^{(1)}\ne0$. We apply the same idea in
five dimensions.

\subsection{Five Copies and a Separating Row}\label{sec:lift}

We now construct the columns used by the algorithm. Index the $D$
coordinates by the contact set $\R$. Take five disjoint copies of the
variables of $\F$, with an extra variable $\tau$ in the first copy
for \secref{sec:queries}. Variables in different
copies commute and those within one copy remain free. Let $\E$ be the
corresponding multipartite skew field. Successive applications of
Klep, Vinnikov, and Vol\v{c}i\v{c}~\cite[Theorem~3.7]{klep} give an
embedding of the tensor product over $\Q$ of the five free skew fields into
$\E$. We write $x^{(\ell)}$ for the copy of $x$ in position $\ell$.

For each internal edge $e$, let $\W_e$ contain one column $c$ per
ordered tuple $(a_1,\ldots,a_5)\in\A_e^5$, allowing repetitions. Set
\begin{equation}\label{eq:lift}
 c[r_1,\ldots,r_5]=\prod_{\ell=1}^{5} a_\ell^{(\ell)}[r_\ell],
 \qquad (r_1,\ldots,r_5)\in\R^5 .
\end{equation}
Identical columns from different edges retain their edge indices.
These columns contain no information about the labeling $f$. We use $f$
only in the following analysis.

As the two-dimensional example shows, a single column can supply
several independent coefficient vectors. We allow repetitions so we
can use this column in a separate copy for each vector.

\begin{lemma}\label{lem:row}
For every essential internal edge $e$, there is a row over $\E$ that is
nonzero on some column in $\W_e$ and zero on all the columns in
$\W_g$ for every internal edge $g\notin F$.
\end{lemma}

\begin{proof}
For a vector $y\in\F^5$, take a rational basis
$\beta_1,\ldots,\beta_q$ of the span of its five entries in $\F$.
Write $y=\sum_{j=1}^q v_j\beta_j$ with $v_j\in\Q^5$.
For $n\in\Q^5$, independence of the $\beta_j$ gives
\[
      n^\top y=0\quad\Longleftrightarrow\quad
      n^\top v_j=0\ \text{ for every }j .
\]
As $y$ ranges over $\mathcal Y_e$, the coefficient vectors span $\Q^5$.
A nonzero normal to their span would contradict \lemref{lem:normal}.
Choose five linearly independent coefficient vectors. For the $\ell$th,
let $y_\ell=B_{h_\ell}a_\ell$ be a vector in $\mathcal Y_e$ whose
expansion contains it. The same vector may supply several coefficients.

\step{The separating row.}
Let $S_5$ denote the permutations of $\{1,\ldots,5\}$. Using the five
fixed rows $h_\ell$, define
\begin{equation}\label{eq:row}
 w[r_1,\ldots,r_5]=
 \sum_{\sigma\in S_5}\sgn(\sigma)
       \prod_{\ell=1}^{5} B_{h_\ell}^{(\ell)}[\sigma(\ell),r_\ell] .
\end{equation}
For a column $c$ in \eqn{eq:lift}, let $y_\ell=B_{h_\ell}a_\ell$
for the entries of its tuple. Expanding \eqn{eq:row} gives
\begin{equation}\label{eq:alternating}
              wc=\sum_{\sigma\in S_5}\sgn(\sigma)
                         \prod_{\ell=1}^{5} y_\ell^{(\ell)}[\sigma(\ell)] .
\end{equation}
Indeed, the sum over $r_1,\ldots,r_5$ separates into five matrix-vector
products. Only factors from different copies are interchanged. In each
copy the matrix entry remains to the left of the column entry.

Expand each $y_\ell=\sum_j v_{\ell j}\beta_{\ell j}$ in its own rational
basis as above. Before embedding into $\E$, the coefficient of
$\beta_{1j_1}\otimes\cdots\otimes\beta_{5j_5}$ in \eqn{eq:alternating} is
\[
                  \det[v_{1j_1}\ \cdots\ v_{5j_5}] .
\]
These elementary tensors are independent over $\Q$. For the tuple chosen
from $e$, one determinant is nonzero, so the image in $\E$ is nonzero.
For a tuple from an edge $g\notin F$, all five vectors $y_\ell$
satisfy the same nonzero rational equation by \lemref{lem:normal}.
All their coefficient vectors lie in its four-dimensional kernel.
Every determinant is then zero, so the same row $w$ vanishes on $\W_g$.
\end{proof}

\subsection{Selecting the Edges}\label{sec:pick}

\begin{proof}[Proof of \lemref{lem:select}]
Order the internal edges by their input indices. If $v$ is a
nonterminal incident with $d_T(v)$ contacts, index those contacts
by $(v,1),\ldots,(v,d_T(v))$. Scan the lists $\W_e$ for $e\in S$
in edge order, with a fixed tuple order within each list. Keep a
column if it increases the rank of the columns kept so far.
Return the set $B$ of edges supplying this basis. Since the columns
have $D^5$ entries, $|B|\le D^5$.

Suppose $S$ contains an essential edge $e$. For any minimum cut $F$,
use a labeling $f$ realizing $F$ and take the row from \lemref{lem:row}.
It is nonzero on some column of $\W_e$, so it must be nonzero on a basis
column. The edge supplying that column lies in $F$. Thus $B$ meets every
minimum cut.

Only the lists at nonterminals occur in \eqn{eq:lift}.
By \lemref{lem:rank}, these lists are unchanged when we reassign the
terminal ends of the contacts, keeping their indices and nonterminal
ends fixed. Hence the scanned columns, their ranks, and the selected set
$B$ are unchanged. This proves the last assertion of the lemma.
The scan makes one rank test per column, hence polynomially many.
\secref{sec:queries} shows how to perform each test in deterministic
polynomial time.
\end{proof}

\section{Proof of the Rank Identity}\label{sec:identity}

We now prove \lemref{lem:rank}. Our goal is to construct the lists
$\A_v$ of \secref{sec:interface} so that the rank of $M(P)$ equals
$D+\Phi(P)$ for every prescription $P$. In $\Phi(P)$ each vertex has
one space, but each edge contributes a separate cost. To account for
these costs, we give each incidence of a nonterminal its own auxiliary
vertex, called a \emph{port}. Additional vertices, called \emph{twins},
allow all incidences of the same vertex to share a single space.

\subsection{The Auxiliary Graph and Its Columns}\label{sec:columns}

\begin{figure}[!htb]
\centering
\begin{tikzpicture}[font=\small,x=1cm,y=1cm]
  \node[term] (s) at (0,0) {$s$};
  \node[point] (u) at (1.12,0) {$u$};
  \node[point] (v) at (2.24,0) {$v$};
  \node[term] (t) at (3.36,0) {$t$};
  \draw[edge] (s)--(u)--(v)--(t);
  \node[root] (r1) at (5.13,.54) {$r_1$};
  \node[root] (r2) at (13.43,.54) {$r_2$};
  \foreach \a/\offset in {u/6.43,v/10.53}{
    \begin{scope}[shift={(\offset,0)}]
      \draw[rounded corners=3pt,fill=black!2,draw=graphline!50]
        (-.51,-1.04) rectangle (2.11,1.02);
      \node[above] at (.8,1.02) {$\a$};
      \node[port] (p\a L) at (0,.54) {};
      \node[port] (p\a R) at (1.60,.54) {};
      \node[twin] (q\a L) at (0,-.55) {};
      \node[twin] (q\a R) at (1.60,-.55) {};
      \foreach \i in {L,R}{
        \foreach \j in {L,R}{\draw[both] (p\a\i)--(q\a\j);}
      }
    \end{scope}
  }
  \draw[contact] (r1)--(puL);
  \draw[contact] (r2)--(pvR);
  \draw[both,line width=.85pt,draw=inkblue] (puR)--node[above] {$uv$} (pvL);
  \node at (1.68,-1.43) {(a) Original path};
  \node at (9.28,-1.43) {(b) Auxiliary digraph};
\end{tikzpicture}
\caption{Squares are ports and the four small circles are twins. Each
double-headed segment represents two opposite arcs. The internal edge
$uv$ joins two ports, while the columns assigned to $uv$ come from all
four twins.}\label{fig:aux}
\end{figure}
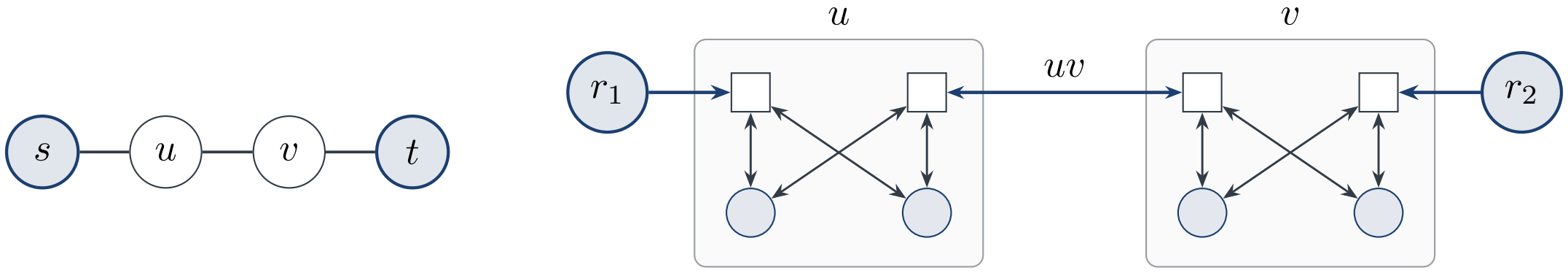

At each nonterminal $v$ of degree $d_v$ make $d_v$ ports, one per
incident edge, and $d_v$ twins. Add the following arcs.
\begin{itemize}
\item Join each port of $v$ to each twin of $v$ by two opposite arcs.
\item For an internal edge, join its two ports by two opposite arcs.
\item For each contact, create a separate \emph{root} with one arc to
the corresponding port. No arc enters a root.
\end{itemize}
Parallel edges use distinct ports. Identify the $D$ roots with the
contact set $\R$. The construction on a path is shown in \figref{fig:aux}.

Assign a distinct free noncommuting variable $x_{ab}$ to each arc
$a\to b$ and a fresh variable $z_b$ to each auxiliary vertex. Work in the
free skew field $\F$ over $\Q$ on these variables. Let $X$ be the
adjacency matrix with entry $x_{ab}$ on each arc and zero elsewhere, and
put $Z=\operatorname{diag}(z_b)$. Define
\[
          H=(Z-X)^{-1},\qquad a_b=H[\R,b]\in\F^D .
\]
The inverse exists since $Z-X$ specializes to the identity at $Z=I$,
$X=0$. The lists in \lemref{lem:rank} are now explicit.
\begin{itemize}
\item For a nonterminal $v$, take $a_b$ for each twin $b$ of $v$.
\item For a terminal $i$, take $a_b$ for both the root and the port
of each contact incident with $i$.
\end{itemize}
There are $O(|E|)$ auxiliary vertices and $O(|E|^2)$ arcs. The lists and
the matrix specifying their entries can therefore be built in polynomial time.

Notice that the auxiliary digraph has one root per contact, even when
several contacts have the same terminal endpoint. Assigning any of
these contacts to a different terminal changes only which \emph{terminal}
list receives its root and port columns. In particular, the matrix $H$
and all the nonterminal lists are independent of these assignments.

\subsection{A Formula for the Left Nullity}\label{sec:proofrank}

Fix $P$. For each auxiliary vertex $b$, let $C_b$ be the rational
subspace whose basis vectors are paired with $a_b$ in $M(P)$.
Thus $C_b=P_v$ at a twin of $v$,
$C_b=L_i$ at the root and port of a contact of $i$, and $C_b=\{0\}$ at
a port of an internal edge. We use $C_b^\perp$ for its orthogonal
complement in $\Q^5$.

Assign each auxiliary vertex $b$ a subspace $S_b\subseteq C_b^\perp$.
At a nonroot $b$, let
\[
        \Delta_b=\dim\left(S_b+\sum_{a\to b}S_a\right)-\dim S_b .
\]
This quantity counts the additional dimensions contributed by the
incoming neighbors of $b$. Each root contributes the dimension of its
own space. Every other vertex incurs a cost of $\Delta_b$.

\begin{lemma}\label{lem:null}
The dimension of the left nullspace of $M(P)$ over $\F$ is
\begin{equation}\label{eq:nullity}
      \max_{S_b\subseteq C_b^\perp}
      \left\{\sum_{r\in\R}\dim S_r-\sum_{b\notin\R}\Delta_b\right\}.
\end{equation}
\end{lemma}

\begin{proof}
\step{A linear system on the auxiliary graph.}
Split a row $h$ of length $5D$ into five blocks. Extend each block by
zeros off the roots and multiply by $H$. Read the five resulting values at
each auxiliary vertex $b$ as a vector $y_b$. Multiplication back by $Z-X$
gives
\begin{equation}\label{eq:system}
  y_b z_b-\sum_{a\to b} y_a x_{ab}=0\qquad (b\notin\R).
\end{equation}
Conversely, any solution gives five rows supported on the roots after
multiplication by $Z-X$, and the root inputs are $y_r z_r$ since no arc
enters $r$. Multiplying by $H$ recovers the solution. The condition
$hM(P)=0$ is precisely $n^\top y_b=0$ for each $n\in C_b$ at every $b$.
Thus the left nullity equals the solution dimension of \eqn{eq:system}
with $y_b$ restricted to $C_b^\perp$ extended to $\F$.

\step{From equations to dimensions.}
We use the shrunk-subspace characterization of noncommutative
rank~\cite{fortin,ivanyos}. For a homogeneous linear system with independent
free variables and rational coefficient maps $B_j$ from a common domain
to a common codomain, its nullity over the free skew field is
\[
       \max_S\left(\dim S-\dim\sum_j B_j(S)\right)
\]
over rational subspaces of the domain. We use the row-vector form of this
characterization, with variables multiplying unknowns on the right.
Equivalently, transpose the system and reverse products in the free skew
field. The rectangular version follows by padding with zeros.

Let $S_b$ be the projection of a test space $S$ onto the coordinates
at $b$. Every coefficient map in \eqn{eq:system} reads only one vertex
block and writes to only one equation block. Thus replacing $S$ by the
direct sum $\bigoplus_b S_b$ leaves every coefficient image unchanged
and can only increase the domain dimension.

In the equation at $b$, the coefficient of $z_b$ contributes $S_b$
and the coefficient of $x_{ab}$ contributes $S_a$. Since the variables
are distinct, we can add the dimensions of the resulting spaces over
the different equation blocks. The difference between the domain
dimension and the dimension of the sum of images is
\[
      \sum_b\dim S_b-
      \sum_{b\notin\R}\dim\left(S_b+\sum_{a\to b}S_a\right)
       =\sum_{r\in\R}\dim S_r-\sum_{b\notin\R}\Delta_b ,
\]
as required.
\end{proof}

\subsection{One Space per Vertex and One Cost per Edge}\label{sec:cost}

\begin{proof}[Proof of \lemref{lem:rank}]
In \eqn{eq:nullity} of \lemref{lem:null}, we first fix the twin spaces at
each nonterminal and then optimize the remaining spaces separately for
each edge. Isolated nonterminals can be ignored since they affect
neither $M(P)$ nor $\Phi(P)$.

\step{Choosing the twin spaces.}
For a nonterminal $v$, let $Q_v$ be the sum of the spaces at its twins
and let $Y_v$ be the sum of the spaces at its ports. We may assume that
every twin of $v$ has space $Q_v$ and every port of $v$ has its space
contained in $Q_v$.

To see this, replace each twin space by $Q_v$ and each port space $S$
by $S\cap Q_v$. These choices are feasible since $Q_v\subseteq P_v^\perp$.
Put $\varepsilon=\dim Y_v-\dim(Y_v\cap Q_v)$. Before the replacement
a twin $b$ of $v$ has cost
\[
          \Delta_b=\dim Y_v-\dim(Y_v\cap S_b)\ge\varepsilon,
\]
because all ports send arcs to $b$ and $S_b\subseteq Q_v$. Afterwards
its cost is zero. The total saving at the $d_v$ twins is at least
$d_v\varepsilon$.

At any port of $v$ the space loses at most $\varepsilon$ dimensions,
since $S\subseteq Y_v$. The sum of its incoming twin spaces remains
$Q_v$, and no incoming port space grows. Thus its cost increases by at
most $\varepsilon$. There are exactly $d_v$ ports to pay for, and no
other cost increases. This proves the claim.

\step{Optimizing the ports.}
Fix the resulting $Q_v$ for all nonterminals, and put $Q_i=L_i^\perp$
for each terminal $i$. All twin costs are now zero. Each remaining
space belongs to a single edge of $G$, so it suffices to consider the
following two cases.

For an internal edge $uv$, let $S\subseteq Q_u$ and $S'\subseteq Q_v$
be its two port spaces. The sum of the port costs is
\begin{align*}
 &\dim(Q_u+S')-\dim S+\dim(Q_v+S)-\dim S'\\
 &\quad=\dim Q_u+\dim Q_v-\dim(Q_u\cap S')-\dim(Q_v\cap S)\\
 &\quad\ge \dim Q_u+\dim Q_v-2\dim(Q_u\cap Q_v)=d(Q_u,Q_v).
\end{align*}
Both ports can take the common space $Q_u\cap Q_v$, attaining equality.

For a contact $iv$, let $R\subseteq Q_i$ be its root space and
$S\subseteq Q_i\cap Q_v$ its port space. The root contribution minus
the port cost is
\begin{align*}
   \dim R-\bigl(\dim(Q_v+R)-\dim S\bigr)
        &=\dim(R\cap Q_v)+\dim S-\dim Q_v\\
        &\le 2\dim(Q_i\cap Q_v)-\dim Q_v\\
        &=4-d(Q_i,Q_v),
\end{align*}
where $\dim Q_i=4$. Equality holds with $R=Q_i$ and $S=Q_i\cap Q_v$.

All these choices can be made simultaneously for any $Q_v\subseteq
P_v^\perp$ at the nonterminals. Summing gives left nullity
\[
   4D-\min_{\substack{Q_i=L_i^\perp\ (i\in T)\\
                       Q_v\subseteq P_v^\perp\ (v\notin T)}}
               \sum_{uv\in E}d(Q_u,Q_v).
\]
Orthogonal complementation preserves $d$ by the dimension formula and
$(Q_u\cap Q_v)^\perp=Q_u^\perp+Q_v^\perp$. Taking $U_v=Q_v^\perp$
identifies the minimum with $\Phi(P)$. Since $M(P)$ has $5D$ rows,
its rank is $5D-(4D-\Phi(P))=D+\Phi(P)$.
\end{proof}

\section{Deterministic Rank Computation}\label{sec:queries}

It remains to implement the rank tests in the basis scan of
\secref{sec:pick}. Each test asks whether appending one column to the
columns kept so far increases their rank. Write $M_*$ for the matrix
after appending the column. Its $D^5$ rows are indexed by contact
tuples as in \eqn{eq:lift}. The scan requires no knowledge of the
prescriptions $P$ used in the analysis of $M(P)$.

Each entry of $M_*$ is a product of five entries of inverse matrices.
The available algorithm for partially commutative rank takes a
\emph{linear} matrix as input. We place all these products in one
block of the inverse of a linear matrix. A Schur complement then
reduces the query to a linear rank computation.

Let $m=|E|$ and let $N$ be the number of auxiliary vertices. There are
$O(m)$ auxiliary vertices, $O(m^2)$ arcs, and at most $2m$ entries in
any list $\A_e$. Thus there are $O(m^6)$ indexed columns in total.
Each is specified by its edge and five twin indices.

\step{A shared linear matrix.}
For $\ell=1,\ldots,5$, let $J_\ell$ act as $Z^{(\ell)}-X^{(\ell)}$
on the $\ell$th coordinate of $\{1,\ldots,N\}^5$ and as the identity on
the other four coordinates. Each inverse changes just one coordinate.
Hence the entry of $J_1^{-1}\cdots J_5^{-1}$ at a root tuple
$(r_1,\ldots,r_5)$ and a twin tuple $(b_1,\ldots,b_5)$ is
$\prod_{\ell=1}^5 H^{(\ell)}[r_\ell,b_\ell]$, exactly the desired entry
in \eqn{eq:lift}.

We use the extra variable $\tau$ from the first class to keep the matrix
homogeneous. Set
\[
 \mathcal L=
 \begin{pmatrix}
 J_1&-\tau I&0&0&0\\
 0&J_2&-\tau I&0&0\\
 0&0&J_3&-\tau I&0\\
 0&0&0&J_4&-\tau I\\
 0&0&0&0&J_5
 \end{pmatrix}.
\]
The identity blocks have order $N^5$. The $(1,5)$ block of $\mathcal L^{-1}$ is
\[
 J_1^{-1}(\tau I)J_2^{-1}(\tau I)J_3^{-1}(\tau I)J_4^{-1}(\tau I)J_5^{-1}
     = J_1^{-1}J_2^{-1}J_3^{-1}J_4^{-1}J_5^{-1}(\tau^4 I).
\]
This equality moves $\tau$ only past factors from classes two through five.

Let $B$ select the root rows of block one and $A$ the requested twin
columns of block five, with repetitions allowed. For the query matrix
$M_*$ we have $B\mathcal L^{-1}A=M_*(\tau^4 I)$. The Schur complement of
$\mathcal L$ below is $(\tau I)M_*(\tau^5 I)$. Its outer factors are
invertible, so
\begin{equation}\label{eq:query}
  \rk_{\E} M_*=
  \rk_{\E}\begin{pmatrix}\mathcal L&\tau A\\-\tau B&0\end{pmatrix}-5N^5 .
\end{equation}

\step{Complexity.}
We apply the deterministic partially commutative rank algorithm
of Arvind, Chatterjee, and Mukhopadhyay~\cite[Theorem~50 in the full version]{arvind}.
For a fixed number of variable classes it computes the rank of a
homogeneous linear matrix over the multipartite skew field in polynomial
bit complexity. Here there are five classes and the coefficients are
$0,1,-1$. There are at most $N^2+1$ variables per class, since each
auxiliary vertex has one diagonal variable and there are no loops or
parallel arcs in the auxiliary graph. Padding with zero rows or columns
preserves the rank. The matrix in \eqn{eq:query} has polynomial order for
any sublist and order $O(N^5)$ during a basis scan, which queries at most
$D^5+1$ columns at a time. All scans share $\mathcal L$ for the current
graph. This completes the proof of \lemref{lem:select}
and hence of Theorems~\ref{thm:network}--\ref{thm:pairs}.

\section{Polynomial Parameter Transformations}\label{sec:transfer}

We now prove \propref{prop:transfer} independently of the network
construction. The reductions show how a polynomial kernel for either
problem would yield one for the other, regardless of how that kernel
is obtained. From \EMC\ to \EMult\ we can simply request all relevant
terminal pairs. In the reverse direction we encode the choice of how
to group the request endpoints in a single instance of \EMC.

\subsection{Encoding One Request}\label{sec:request}

Fix $q\ge2$. We call terminal labels colors and give the new terminals
$t_0,t_1,\ldots,t_q$ colors $0,1,\ldots,q$, respectively. The colors in
$[q]=\{1,\ldots,q\}$ are \emph{ordinary}, as are the terminals $t_1,\ldots,t_q$.
For one request $\{x,y\}$ we construct a graph
whose minimum contribution to the cut, for fixed colors of $x$ and $y$,
drops by one precisely when these colors are ordinary and distinct.

\begin{figure}[!htb]
\centering
\begin{tikzpicture}[font=\small,x=1cm,y=1cm,
 dot/.style={circle,draw=inkblue,minimum size=6.7mm,inner sep=1pt,fill=white},
 box/.style={draw=inkblue!46,fill=softblue,rounded corners=2pt,minimum width=2.6cm,
 minimum height=7.3mm,inner sep=2pt,font=\small}]
 \foreach \pos/\name/\lab in {0/x/x,3.45/u/u_i,6.9/v/v_i,10.35/y/y}{
   \node[dot] (\name) at (\pos,0) {$\lab$};
 }
 \draw[edge] (x)--(u)--(v)--(y);
 \node[box] (X) at (0,-1.34) {$t_j,\ j\in[q]$};
 \node[box] (U) at (3.45,-1.34) {$t_0,\ t_i$};
 \node[box] (V) at (6.9,-1.34) {$t_j,\ 0\le j\le q,\ j\ne i$};
 \node[box] (Y) at (10.35,-1.34) {$t_j,\ j\in[q]$};
 \foreach \a/\b/\w in {x/X/1,u/U/2,v/V/2,y/Y/1}{
   \draw[inkblue,dashed] (\a) -- node[right,font=\small] {$\w$} (\b);
 }
\end{tikzpicture}
\caption{One of the $q$ paths for the request $\{x,y\}$. The number
beside a dashed line is the multiplicity of the edges to \emph{each}
terminal listed below the vertex. The solid edges have unit cost.}
\label{fig:request}
\end{figure}
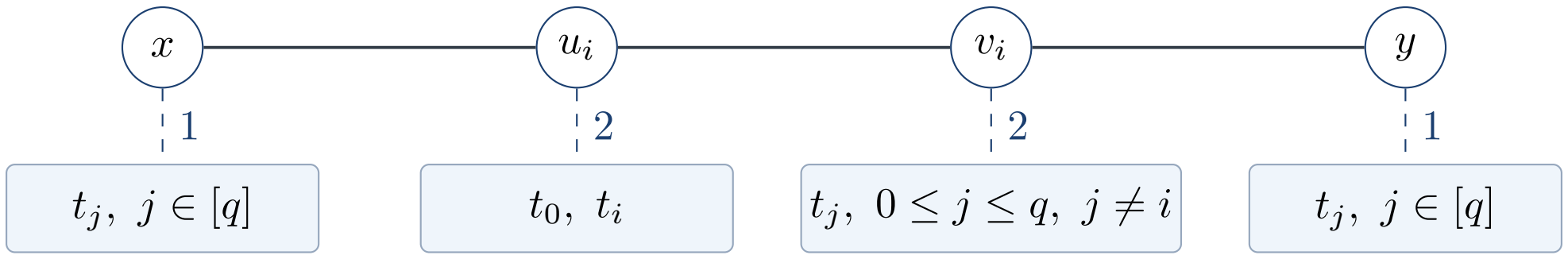

Choose either order of the two endpoints. For each $i\in[q]$ add the
path $x,u_i,v_i,y$ with fresh internal vertices. Join each of $x,y$
once to each ordinary terminal, $u_i$ twice to each of $t_0,t_i$, and
$v_i$ twice to every terminal except $t_i$. All of these edges are
added separately for each $i$, as in \figref{fig:request}.

\begin{lemma}\label{lem:request}
With $x,y$ fixed to colors $a,b\in\{0,\ldots,q\}$, the minimum number
of crossing edges in the construction for $\{x,y\}$ is
\[
             4q^2-\ind{a,b\in[q]\ \text{and}\ a\ne b}.
\]
\end{lemma}
\begin{proof}
Fix $i$. We may restrict $u_i$ to the list $\{0,i\}$ and $v_i$ to
$\{0,\ldots,q\}\setminus\{i\}$. Recoloring either vertex from outside
its list to a listed color saves two terminal edges and can cost at
most two path edges.

First color both internal vertices $0$. If $x$ has an ordinary color,
it pays $q-1$ for edges to terminals and one for the edge to $u_i$.
If its color is $0$, it pays $q$ for edges to terminals and zero for
the edge to $u_i$. Thus each endpoint contributes $q$ in either case.
The total is
\[
       \underbrace{2q}_{x,y}+\underbrace{2}_{u_i}
                  +\underbrace{2(q-1)}_{v_i}=4q .
\]

With both lists respected, the terminal cost is fixed. If either internal
color is $0$, the path passes through $0$ and cannot cost less than
before. Otherwise the middle edge crosses, since the lists share only
$0$. To improve on the initial path cost of at most two, both outer
edges must be uncut and both endpoint colors must be ordinary. This
saves one exactly when $a=i$ and $b\in[q]\setminus\{i\}$. For distinct
ordinary colors exactly one index $i$ gives this saving. In all other
cases no index does. The internal vertices of the paths are disjoint,
so the costs add.
\end{proof}

\subsection{The Two Reductions}\label{sec:both}

\begin{proof}[Proof of \propref{prop:transfer}]
\step{From \EMult\ to \EMC.}
We may assume $r\ge1$ and $1\le k\le |E|$, since the other cases are
immediate. Use $q=\lceil\sqrt{2r}\rceil$. Keep $G$ and add the
construction of \lemref{lem:request} for every pair. The $q+1$ new
vertices $t_0,\ldots,t_q$ are the only terminals and are shared by
all requests. Replace every new edge by $k+1$ parallel copies, leaving
the original edges unchanged. Use the budget
\[
              K=k+(k+1)r(4q^2-1)=O(kr^2).
\]
Given a multicut of size at most $k$, form a \emph{simple} graph on the
remaining components. Join two components if some request has one end
in each. This graph has at most $r$ edges and is $q$-colorable. Indeed,
a nonempty subgraph of minimum degree at least $q$ would have at least
$q+1$ vertices and hence at least $q(q+1)/2>r$ edges. Repeatedly remove a
vertex of degree less than $q$ and color in reverse order. Assign each
component its ordinary color. At most $k$ original edges cross.
By \lemref{lem:request}, we can extend this coloring independently
for each request at cost $(k+1)(4q^2-1)$ per request, for a total
cost of at most $K$.

Conversely, the new edges cost at least $(k+1)r(4q^2-1)$.
A single request whose ends have equal colors or use color $0$
would cost an extra $k+1$, exceeding the budget. Thus every requested
pair has different colors and at most $k$ original edges cross. Deleting
those edges gives the required multicut. The construction has polynomial
size since $k\le|E|$. To make the graph simple, subdivide each parallel
edge once with a fresh vertex. For fixed endpoint colors, the minimum
cost on the new path is one if the colors differ and zero otherwise.

\step{From \EMC\ to \EMult.}
Discard components with at most one terminal. A component with $s\ge2$
terminals requires at least $s-1$ deletions because one edge deletion
increases the component count by at most one. If the sum of these
bounds exceeds $k$, return a fixed \NO-instance. Otherwise at most
$2k$ terminals remain, as $s\le 2(s-1)$ for $s\ge2$. Request all pairs
within each component. This gives an equivalent \EMult instance with
$r\le\binom{2k}{2}$.

To obtain a kernel in either direction, apply the corresponding
transformation, kernelize, and transform the small instance back.
\end{proof}

Applying \thmref{thm:main} at budget $K$ and transforming back gives
$O(r^{12} k^6)$ vertices and edges for \EMult. However, using \lemref{lem:mark}
at threshold $k$ gives the smaller bound of $O(r^5 k^6)$ in
\thmref{thm:pairs}.

\section{Conclusion and Discussion}\label{sec:conclusion}

Given a graph with total terminal degree $\kappa$,
we can construct a multicut-mimicking network with at most
$\kappa^6+\kappa$ edges
in deterministic polynomial time. Truncating the values at a prescribed
budget also gives polynomial kernels for \EMC\ and \EMult\ under
their respective parameterizations. We also give transformations in
\secref{sec:transfer} that relate the two kernel questions independently
of the network construction.

\step{Relation to vertex deletion.}
A polynomial kernel for \VMC\ parameterized by the deletion budget $k$
would imply polynomial kernels for both edge-deletion problems under
their respective parameterizations. Indeed, given an instance of \EMC,
take its line graph and add an undeletable vertex for each terminal,
adjacent to all vertices representing its incident edges. This reduction
preserves the deletion budget. The claim then follows together with
\propref{prop:transfer}.

This implication alone, however, yields neither the specific kernel size
bounds in Theorems~\ref{thm:main} and~\ref{thm:pairs} nor the
multicut-mimicking network in \thmref{thm:network} that simultaneously
preserves the optimum for every terminal partition.

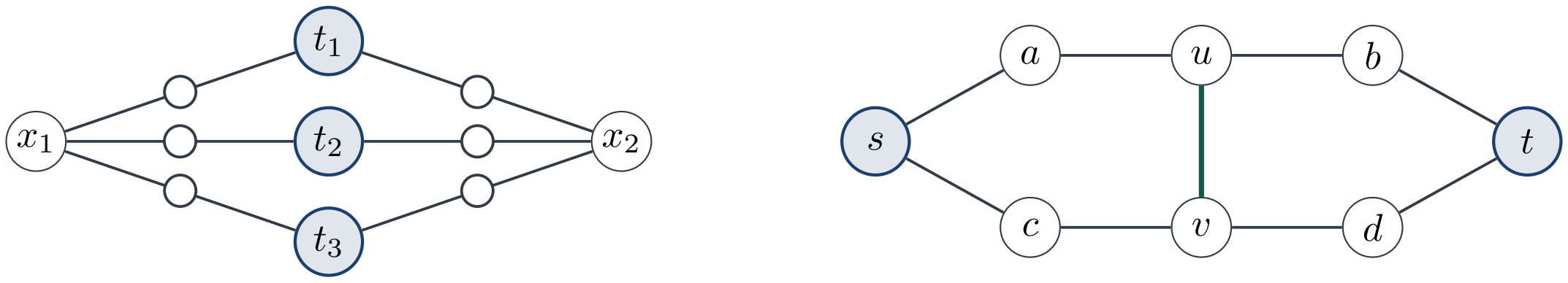
\begin{figure}[!thb]
\centering
\begin{tikzpicture}[x=1cm,y=1cm,font=\small,
    simple/.style={point,minimum size=5.4mm},
    special/.style={term,minimum size=6.1mm}]
  \node[simple] (h1) at (0,0) {$x_1$};
  \node[simple] (h2) at (5.3,0) {$x_2$};
  \foreach \i/\y in {1/.91,2/0,3/-.91}{
    \node[special] (t\i) at (2.65,\y) {$t_{\i}$};
    \foreach \j in {1,2}{
      \draw[edge] (h\j) -- (t\i) node[midway,circle,draw=graphline,
             fill=white,inner sep=0pt,minimum size=2.85mm] {};
    }
  }
  \node[special] (vs) at (7.6,0) {$s$};
  \node[special] (vt) at (13.5,0) {$t$};
  \foreach \name/\x/\y in {a/9/.78,u/10.55/.78,b/12.1/.78,
                                c/9/-.78,v/10.55/-.78,d/12.1/-.78}{
    \node[simple] (\name) at (\x,\y) {$\name$};
  }
  \draw[edge] (vs)--(a)--(u)--(b)--(vt) (vs)--(c)--(v)--(d)--(vt);
  \draw[line width=1.35pt,inkgreen] (u)--(v);
  \node at (2.65,-1.53) {(a) Shared isolating separators};
  \node at (10.55,-1.53) {(b) Contracting $uv$ lowers the cost};
\end{tikzpicture}
\caption{Two obstructions for vertex deletion. The shaded vertices are
terminals. In (a), deleting $x_1,x_2$ isolates all three terminals. In (b),
one deletion suffices only after the contraction.}\label{fig:vertex}
\end{figure}

A natural question is whether our techniques can, in turn, yield a
polynomial kernel for \VMC. Unfortunately, two key steps in our
kernelization for \EMC\ fail in the vertex-deletion setting
(\figref{fig:vertex}).

The count in \eqn{eq:budget} charges each cut edge to two label boundaries.
A single deleted vertex can help isolate every terminal. Subdivide each
edge of $K_{q,r}$ once, taking the $q$ vertices on the first side as
terminals, where $q\ge3$ and $r\ge1$ (\figref{fig:vertex}a).
Deleting the $r$ vertices on the other side suffices. Any two terminals
have $r$ internally vertex-disjoint paths between them, so the optimum
and every minimum isolating vertex separator have size $r$. The isolating
values sum to $qr$, unbounded for $r=1$ and equal to $k^2$ for $q=r=k$.

Contraction also fails. Join the middle vertices $u,v$ of two internally
disjoint paths $s,a,u,b,t$ and $s,c,v,d,t$ (\figref{fig:vertex}b).
Deleting $a$ and $c$ is optimal and leaves $u$ and $v$ intact. Yet
contracting $uv$ lowers the optimum from two to one, since deleting the
merged vertex destroys both paths. Even an optimum that spares both
endpoints cannot justify this contraction.

Eiben, Sharma, and Wahlstr\"om~\cite[Theorem~1.3]{eiben} obtained a
deterministic kernel of size $k^{O(\log k)}$ for \VMC. Whether \VMC\ on general
graphs with an unrestricted number of undeletable terminals admits a
polynomial kernel parameterized solely by the deletion budget $k$
remains open.

\section*{AI Disclosure}
\phantomsection\addcontentsline{toc}{section}{AI Disclosure}

In mid-October 2026, we obtained a polynomial kernel for \EMC.
Initially, we used OpenAI's Dot to discuss possible approaches to
polynomial kernelization for \EMC\ and \VMC, shared some of our ideas
with the AI agent, and asked it to investigate these problems further.
This investigation led to a polynomial kernel for \EMC\ parameterized
solely by the deletion budget.

Since a polynomial kernel for \VMC\ would also imply a polynomial
kernel for \EMC, we did not immediately write up this result. Instead,
we continued to investigate related problems, particularly \VMC, in the
hope of resolving the more general problem. During this period, we worked
successively with OpenAI's GPT-6 Astra, GPT-6.1, GPT-6.2 Astra, and,
most recently, GPT-6.3 Astra to explore different approaches and to
develop and refine the proofs through repeated discussions.

Although we have not succeeded in obtaining a polynomial kernel for
\VMC, revisiting and simplifying our proof for \EMC\ gradually revealed
a broader scope for the original approach. In particular, with the help
of AI, we observed that the edge selection algorithm does not depend
on the terminal endpoints of the contacts. This observation allowed us
to use the same selection procedure for all terminal partitions, leading
to a polynomial-size multicut-mimicking network. By further considering the preservation
of cut values up to a given budget, we obtained a polynomial kernel
for \EMult. In subsequent discussions with AI, we also developed direct
reductions in both directions between \EMC\ and \EMult, establishing
their equivalence with respect to polynomial kernelization under their
respective parameterizations.

These developments also changed our perspective on the original result.
Even if a polynomial kernel for \VMC\ were obtained, its existence alone
would imply neither a polynomial-size multicut-mimicking network
nor the specific kernel size bounds established in this paper. The direct
connection between the two edge-deletion problems is also of independent
interest. We therefore felt that these results warranted a treatment of
their own and decided to present them together in this version of the paper.

Throughout the research and preparation of this paper, we also used the
aforementioned GPT-6 models, as well as Google's Gemini 4 Argon and Gemini
4 Hydrogen, to help us understand and examine the proofs, simplify technical
arguments, organize the exposition, draft and revise the English text,
and prepare the figures.

The authors take full responsibility for the content and correctness
of this paper.



\begin{thebibliography}{BHKM12}
\phantomsection\addcontentsline{toc}{section}{References}
\setlength{\itemsep}{4.2pt plus 1pt minus .5pt}
\setlength{\parskip}{0pt}
\raggedright

\bibitem[ACM24]{arvind}
Vikraman Arvind, Abhranil Chatterjee, and Partha Mukhopadhyay.
\paper{10.1109/FOCS61266.2024.00042}{Trading determinism for noncommutativity in Edmonds' problem}.
In \emph{Proceedings of FOCS}, pages 539--559, 2024.
Full version available at \arxiv{2404.07986}.

\bibitem[ALLS24]{anand}
Aditya Anand, Euiwoong Lee, Jason Li, and Thatchaphol Saranurak.
\paper{10.1145/3618260.3649747}{Approximating small sparse cuts}.
In \emph{Proceedings of STOC}, pages 319--330, 2024.
Full version available at \arxiv{2403.08983}.

\bibitem[BDT18]{bousquet}
Nicolas Bousquet, Jean Daligault, and St\'ephan Thomass\'e.
\paper{10.1137/140961808}{Multicut is FPT}.
\emph{SIAM Journal on Computing}, 47(1):166--207, 2018.

\bibitem[BHKM12]{bateni}
Mohammad Hossein Bateni, Mohammad Taghi Hajiaghayi, Philip N. Klein, and
Claire Mathieu.
\paper{10.1137/1.9781611973099.54}{A polynomial-time approximation scheme for planar multiway cut}.
In \emph{Proceedings of SODA}, pages 639--655, 2012.

\bibitem[BHPZ26]{brakensiek}
Joshua Brakensiek, Neng Huang, Aaron Potechin, and Uri Zwick.
\paper{10.1145/3798129.3800853}{Improved approximation algorithms for Multiway Cut by large mixtures of new and old rounding schemes}.
In \emph{Proceedings of STOC}, pages 1441--1452, 2026.
Full version available at \arxiv{2603.28700}.

\bibitem[BVZ01]{boykov}
Yuri Boykov, Olga Veksler, and Ramin Zabih.
\paper{10.1109/34.969114}{Fast approximate energy minimization via graph cuts}.
\emph{IEEE Transactions on Pattern Analysis and Machine Intelligence},
23(11):1222--1239, 2001.

\bibitem[CCF14]{cao}
Yixin Cao, Jianer Chen, and Jia-Hao Fan.
\paper{10.1016/j.ipl.2013.12.001}{An $O^*(1.84^k)$ parameterized algorithm for the multiterminal cut problem}.
\emph{Information Processing Letters}, 114(4):167--173, 2014.

\bibitem[CDK$^+$21]{chalermsook}
Parinya Chalermsook, Syamantak Das, Yunbum Kook, Bundit Laekhanukit,
Yang P. Liu, Richard Peng, Mark Sellke, and Daniel Vaz.
\paper{10.1137/1.9781611976465.74}{Vertex sparsification for edge connectivity}.
In \emph{Proceedings of SODA}, pages 1206--1225, 2021.

\bibitem[CKP$^+$14]{clique}
Marek Cygan, Stefan Kratsch, Marcin Pilipczuk, Micha\l{} Pilipczuk, and
Magnus Wahlstr\"om.
\paper{10.1145/2594439}{Clique cover and graph separation: New incompressibility results}.
\emph{ACM Transactions on Computation Theory}, 6(2), Article 6, 2014.

\bibitem[CKR00]{ckr}
Gruia C\u{a}linescu, Howard Karloff, and Yuval Rabani.
\paper{10.1006/jcss.1999.1687}{An improved approximation algorithm for Multiway Cut}.
\emph{Journal of Computer and System Sciences}, 60(3):564--574, 2000.

\bibitem[CPPW13]{cygan}
Marek Cygan, Marcin Pilipczuk, Micha\l{} Pilipczuk, and Jakub Onufry
Wojtaszczyk.
\paper{10.1145/2462896.2462899}{On Multiway Cut parameterized above lower bounds}.
\emph{ACM Transactions on Computation Theory}, 5(1), Article 3, 2013.

\bibitem[DJP$^+$94]{dahlhaus}
Elias Dahlhaus, David S. Johnson, Christos H. Papadimitriou,
Paul D. Seymour, and Mihalis Yannakakis.
\paper{10.1137/S0097539792225297}{The complexity of multiterminal cuts}.
\emph{SIAM Journal on Computing}, 23(4):864--894, 1994.

\bibitem[ESW26]{eiben}
Eduard Eiben, Roohani Sharma, and Magnus Wahlstr\"om.
\href{https://arxiv.org/abs/2611.07880}{Quasi-polynomial-sized vertex multicut-mimicking networks and kernelization for Vertex Multiway Cut}.
\arxiv{2611.07880}, 2026.

\bibitem[FGMS12]{dagstuhl}
Michael R. Fellows, Jiong Guo, D\'aniel Marx, and Saket Saurabh, editors.
\paper{10.4230/DagRep.2.6.26}{Data reduction and problem kernels (Dagstuhl Seminar 12241)}.
\emph{Dagstuhl Reports}, 2(6):26--50, 2012.
Section~4.13 by Stefan Kratsch and Magnus Wahlstr\"om.

\bibitem[FLPS16]{fomin}
Fedor V. Fomin, Daniel Lokshtanov, Fahad Panolan, and Saket Saurabh.
\paper{10.1145/2886094}{Efficient computation of representative families with applications in parameterized and exact algorithms}.
\emph{Journal of the ACM}, 63(4), Article 39, 2016.

\bibitem[FR04]{fortin}
Marc Fortin and Christophe Reutenauer.
\href{https://www.mat.univie.ac.at/~slc/s/s52reut.html}{Commutative/noncommutative rank of linear matrices and subspaces of matrices of low rank}.
\emph{S\'eminaire Lotharingien de Combinatoire}, 52, Article B52f, 2004.

\bibitem[HKNR98]{hagerup}
Torben Hagerup, Jyrki Katajainen, Naomi Nishimura, and Prabhakar Ragde.
\paper{10.1006/jcss.1998.1592}{Characterizing multiterminal flow networks and computing flows in networks of small treewidth}.
\emph{Journal of Computer and System Sciences}, 57(3):366--375, 1998.

\bibitem[IQS18]{ivanyos}
G\'abor Ivanyos, Youming Qiao, and K. V. Subrahmanyam.
\paper{10.1007/s00037-018-0165-7}{Constructive non-commutative rank computation is in deterministic polynomial time}.
\emph{Computational Complexity}, 27(4):561--593, 2018.

\bibitem[Jan26]{jansen}
Bart M. P. Jansen.
\paper{10.1016/j.cosrev.2026.101035}{Quo Vadis, Kernelization?}
\emph{Computer Science Review}, 62:101035, 2026.

\bibitem[JMP$^+$26]{johnson}
Matthew Johnson, Barnaby Martin, Sukanya Pandey, Dani\"el Paulusma,
Siani Smith, and Erik Jan van Leeuwen.
\paper{10.1007/s00453-026-01412-5}{Edge Multiway Cut and Node Multiway Cut are hard for planar subcubic graphs}.
\emph{Algorithmica}, 88(6), Article 66, 2026.

\bibitem[JPvL21]{jansenplanar}
Bart M. P. Jansen, Marcin L. Pilipczuk, and Erik Jan van Leeuwen.
\paper{10.1137/20M1353782}{A deterministic polynomial kernel for Odd Cycle Transversal and Vertex Multiway Cut in planar graphs}.
\emph{SIAM Journal on Discrete Mathematics}, 35(4):2387--2429, 2021.

\bibitem[KK26]{koana}
Tomohiro Koana and Soh Kumabe.
\href{https://arxiv.org/abs/2609.29141}{A deterministic polynomial kernel for Odd Cycle Transversal}.
\arxiv{2609.29141}, 2026.

\bibitem[KM12]{klein}
Philip N. Klein and D\'aniel Marx.
\paper{10.1007/978-3-642-31594-7_48}{Solving planar $k$-terminal cut in $O(n^{c\sqrt{k}})$ time}.
In \emph{Proceedings of ICALP}, volume 7391 of \emph{Lecture Notes in Computer Science},
pages 569--580, 2012.

\bibitem[KPZ19]{karpov}
Nikolai Karpov, Marcin Pilipczuk, and Anna Zych-Pawlewicz.
\paper{10.1007/s00453-018-0504-8}{An exponential lower bound for cut sparsifiers in planar graphs}.
\emph{Algorithmica}, 81:4029--4042, 2019.

\bibitem[KR13]{krauthgamer}
Robert Krauthgamer and Inbal Rika.
\paper{10.1137/1.9781611973105.128}{Mimicking networks and succinct representations of terminal cuts}.
In \emph{Proceedings of SODA}, pages 1789--1799, 2013.

\bibitem[KT02]{kleinberg}
Jon Kleinberg and \'Eva Tardos.
\paper{10.1145/585265.585268}{Approximation algorithms for classification problems with pairwise relationships: Metric labeling and Markov random fields}.
\emph{Journal of the ACM}, 49(5):616--639, 2002.

\bibitem[KVV20]{klep}
Igor Klep, Victor Vinnikov, and Jurij Vol\v{c}i\v{c}.
\paper{10.4171/DM/777}{Multipartite rational functions}.
\emph{Documenta Mathematica}, 25:1285--1313, 2020.
Full version available at \arxiv{1509.03316}.

\bibitem[KW20]{kw}
Stefan Kratsch and Magnus Wahlstr\"om.
\paper{10.1145/3390887}{Representative sets and irrelevant vertices: New tools for kernelization}.
\emph{Journal of the ACM}, 67(3), Article 16, 2020.

\bibitem[Liu23]{liu}
Yang P. Liu.
\paper{10.4230/LIPIcs.ITCS.2023.83}{Vertex sparsification for edge connectivity in polynomial time}.
In \emph{Proceedings of ITCS}, volume 251 of \emph{LIPIcs}, pages 83:1--83:15, 2023.

\bibitem[LP20]{li}
Jason Li and Debmalya Panigrahi.
\paper{10.1109/FOCS46700.2020.00017}{Deterministic min-cut in poly-logarithmic max-flows}.
In \emph{Proceedings of FOCS}, pages 85--92, 2020.

\bibitem[Mar06]{marx}
D\'aniel Marx.
\paper{10.1016/j.tcs.2005.10.007}{Parameterized graph separation problems}.
\emph{Theoretical Computer Science}, 351(3):394--406, 2006.

\bibitem[MR14]{razgon}
D\'aniel Marx and Igor Razgon.
\paper{10.1137/110855247}{Fixed-parameter tractability of Multicut parameterized by the size of the cutset}.
\emph{SIAM Journal on Computing}, 43(2):355--388, 2014.

\bibitem[PPSvL18]{planar}
Marcin Pilipczuk, Micha\l{} Pilipczuk, Piotr Sankowski, and Erik Jan van Leeuwen.
\paper{10.1145/3239560}{Network sparsification for Steiner problems on planar and bounded-genus graphs}.
\emph{ACM Transactions on Algorithms}, 14(4), Article 53, 2018.

\bibitem[PW16]{directedmulticut}
Marcin Pilipczuk and Magnus Wahlstr\"om.
\paper{10.1137/1.9781611974331.ch81}{Directed Multicut is $\mathrm{W}[1]$-hard, even for four terminal pairs}.
In \emph{Proceedings of SODA}, pages 1167--1178, 2016.

\bibitem[SV14]{sharma}
Ankit Sharma and Jan Vondr\'ak.
\paper{10.1145/2591796.2591866}{Multiway Cut, pairwise realizable distributions, and descending thresholds}.
In \emph{Proceedings of STOC}, pages 724--733, 2014.

\bibitem[Wah22]{wahlstrom}
Magnus Wahlstr\"om.
\paper{10.1145/3501304}{Quasipolynomial multicut-mimicking networks and kernels for Multiway Cut problems}.
\emph{ACM Transactions on Algorithms}, 18(2), Article 15, 2022.

\bibitem[Xia10]{xiao}
Mingyu Xiao.
\paper{10.1007/s00224-009-9215-5}{Simple and improved parameterized algorithms for multiterminal cuts}.
\emph{Theory of Computing Systems}, 46(4):723--736, 2010.

\end{thebibliography}
\end{document}